\documentclass[
 reprint,
 amsmath,
 amssymb,
 aps,
 prd
]{revtex4-2}

\usepackage[T1]{fontenc}

\usepackage{xcolor}

\usepackage[normalem]{ulem}
\usepackage{graphicx}
\usepackage{dcolumn}
\usepackage{bm}

\begin{document}

\preprint{APS/123-QED}

\title{A game theory based algorithm for identifying gravitationally bound substructures}

\author{Jayesh Saraswat}
\affiliation{
 Manipal Centre for Natural Sciences, Manipal Academy of Higher Education, Manipal, India
}

\author{Surajit Paul}
 \email{surajit.paul@manipal.edu}
\affiliation{
 Manipal Centre for Natural Sciences, Manipal Academy of Higher Education, Manipal, India
}

\author{Prateek Gupta}
\affiliation{
 Thüringer Landessternwarte, Sternwarte 5, Tautenburg-07778, Germany
}

\date{\today}

\begin{abstract}

Identifying gravitationally self-bound subhalos within cosmological simulations remains a fundamental challenge due to tidal stripping, overlapping structures, and ambiguous particle memberships in dense environments. The existing subhalo finders agree well on which satellites exist but disagree on which particles belong to them, and hence on satellite masses, because the membership of a particle near a satellite boundary is decided implicitly by each algorithm. In our work, we make this decision explicit. A particle is admitted by a structure if it is bound to that structure's own members, with the Hubble flow included, and lies within its tidal (Jacobi) radius; among the structures that admit it, it belongs to the innermost. Treating particles as players of a coalition-formation game, a catalog that satisfies this rule is a Nash equilibrium, and any catalog can be checked against it particle by particle. We present a novel Coalition-SUBhalo FINDer (\textsc{c-subfind}), which seeds candidate structures at density peaks, grows them by binding, and drives the resulting partition toward equilibrium through unbinding, tidal stripping, and reclaiming.

We apply \textsc{c-subfind} to 24 hosts from the dark-matter-only IllustrisTNG50, TNG100 and TNG300 simulations, spanning $3\times10^{11}$--$10^{14}\,{\rm M}_\odot$, and compare it with \textsc{subfind} and \textsc{rockstar}. \textsc{c-subfind}'s catalogs satisfy the rule exactly in all 23 relaxed hosts, and its boundaries do not depend on the partition from which it starts. The other finders violate the rule in every host, in opposite directions: \textsc{subfind}'s density contours mostly leave bound satellite material in the host, whereas \textsc{rockstar} keeps material beyond the tidal radius. A finder-neutral test of the subsequent dynamics confirms the tidal boundary on both sides: material that only \textsc{c-subfind} assigns to a satellite stays bound like securely bound material of the same energy, whereas the material that the other finders assign beyond it is lost faster in every host. Population statistics are nevertheless robust: \textsc{c-subfind} and \textsc{subfind} agree on satellite abundance and total satellite mass to within a few per cent, because their boundary differences largely cancel. The masses of individual satellites, in contrast, depend on the finder. On a cluster from the Symphony zoom-in simulations, \textsc{c-subfind} recovers every subhalo followed by the particle-tracking finder \textsc{symfind}, with masses that agree with its tidally limited masses to 1--2\% beyond $0.3\,R_{\rm vir}$. In merging hosts, the limitation of a tidal radius measured against a single host becomes apparent. 

The proposed algorithm thus changes subhalo identification from an implicit by-product of an algorithm into an explicit physical rule, enforced and verified for every particle and confirmed by the dynamics. In future, the same rule and its certificate can serve as a common standard against which any finder's catalog is checked.

\end{abstract}

\maketitle


\section{\label{sec:Introduction} Introduction}

The extensive galaxy redshift surveys \cite{Stoughton_2002, Laureijs_2011, LSST_2012, Kuijken_2019, Ivezic_2019, Euclid_PrepII_2020, Abdurro_uf_2022, Euclid_2025} and contemporary cosmological simulations \cite{Springel_2005, Boylan_Kolchin_2009, Klypin_2011, Le_Brun_2014, Pillepich_TNGStellarMass_2018, Pakmor_2023} help elucidate the three-dimensional cosmic web formation of the Universe. The hierarchical growth of gravitationally bound dark matter (DM) structures within the framework of the $\Lambda$CDM cosmological model \cite{White_Rees_1978, Planck} is considered to be responsible for the formation of large-scale structure (LSS) of the Universe. In this paradigm, the small primordial density fluctuations gradually collapse under gravitational instability to form DM haloes, which subsequently merge and accrete surrounding material, giving rise to progressively larger structures over cosmological timescales. Cosmological simulations show that dark matter haloes host rich populations of embedded substructures that survive as dynamically distinct subhaloes through successive mergers and accretion \cite{Springel_2008, Diemand_2007}. On scales of $\sim1$--$10$ Mpc, both cosmological simulations and galaxy redshift surveys reveal an inhomogeneous galaxy distribution, with galaxies preferentially forming gravitationally bound groups and clusters that trace the densest regions of the large-scale structure. Together with filaments and voids, these systems constitute the so-called large-scale cosmic web structure. When averaged over sufficiently large scales, typically exceeding several hundred Mpc, the Universe exhibits statistical homogeneity \cite{Coil_2013}.

Among the various constituents of the cosmic web, dark matter haloes and their embedded subhaloes present a particularly challenging and scientifically important identification problem. Within the hierarchical paradigm of structure formation, galaxies primarily form and evolve within dark matter haloes, while subhaloes represent the dynamically distinct remnants of successive mergers and accretion events. Their spatial distributions, merger histories, and tidal evolution strongly influence galaxy formation and observable properties across a wide range of mass scales \cite{Klypin_1999, Boylan_Kolchin_2009, Diemand_2011, Klypin_2011}. Reliable subhalo catalogs are therefore indispensable for studies of the galaxy-halo connection, satellite evolution, gravitational lensing, and dark matter phenomenology \cite{Kravtsov_2010, Wechsler_2018}. The fundamental role of haloes and subhaloes in galaxy formation and cosmology has consequently driven the development of a wide variety of identification algorithms over the past several decades. Early halo finders primarily focused on isolated structures and relied on spatial proximity or density-based approaches, such as Friends-of-Friends (\textsc{fof}) \cite{Davis_1985} and Spherical Overdensity (\textsc{so}) \cite{Gunn_Gott_1972, Press_Schechter_1974} techniques. As cosmological simulations have achieved progressively higher resolution, revealing increasingly rich substructure populations, more sophisticated methodologies have emerged based on adaptive density topology, phase-space information, temporal tracking, and iterative gravitational unbinding procedures \cite{Springel_2001, Behroozi_ROCKSTAR_2013}. Modern subhalo finders, therefore, employ complementary strategies to address the complexity of non-linear structure formation \cite{Knebe_2011, Knebe_2013_Galaxies_going_MAD}. Configuration-space methods, such as \textsc{subfind} \cite{Springel_2001} and AMIGA Halo Finder (\textsc{ahf}) \cite{Knollmann_2009}, identify overdense regions through local spatial clustering and density topology, whereas phase-space approaches, including Robust Overdensity Calculation using K-Space Topologically Adaptive Refinement (\textsc{rockstar}) \cite{Behroozi_ROCKSTAR_2013} and VELOCIraptor \cite{Elahi_2019}, incorporate both positional and velocity information to improve the separation of overlapping structures in dynamically crowded environments. Temporally aware frameworks further exploit cross-snapshot evolution and particle tracking to preserve dynamically persistent substructures during mergers and tidal interactions \cite{Behroozi_ROCKSTAR_2013}. The advent of modern cosmological simulation suites, such as Millennium \cite{Springel_2005}, IllustrisTNG \cite{Nelson_TNGPDR_2019}, EAGLE \cite{Schaye_2015}, and SIMBA \cite{Dave_2019}, which routinely evolve highly complex, multi-scale gravitational systems spanning enormous dynamic ranges, has further intensified the demand for robust and physically motivated subhalo identification techniques.

Despite these methodological advances, robust identification of substructure embedded within dense host environments remains a major challenge. Subhaloes evolve within dynamically complex systems, where tidal stripping, dynamical heating, and repeated gravitational interactions continuously modify their internal structures and particle distributions \cite{Tormen_1997, Tormen_Diaferio_Syer_1998, Moore_1999, Boylan_Kolchin_2009, Diemand_2011}. As subhaloes lose mass through tidal disruption, their density contrast relative to the host background progressively decreases, making them increasingly difficult to distinguish from diffuse host material \cite{Hayashi_2003, Diemand_2011, Onions_2012}. The problem becomes particularly severe in crowded regions near the centers of massive host haloes, where multiple overlapping structures coexist within strongly non-linear gravitational environments \cite{Diemand_2011, Knebe_2013}. Under such conditions, particles near the boundaries of neighboring substructures may experience comparable gravitational influences from competing systems, leading to ambiguous particle assignments and the artificial suppression of dynamically fragile satellite populations \cite{Onions_2012, Behroozi_ROCKSTAR_2013}. Transient overdensities generated through tidal stripping and phase mixing further blur the distinction between physically persistent substructures and short-lived dynamical features \cite{Moore_1999, Hayashi_2003, Diemand_2011}. Consequently, methods that rely exclusively on instantaneous density fields or local spatial clustering often struggle to recover physically meaningful substructures in such environments. Reliable subhalo identification, therefore, requires not only the recovery of dense cores but also the preservation of dynamical coherence, temporal persistence, and gravitational self-consistency throughout the host system's evolution \cite{Springel_2001, Diemand_2011, Behroozi_ROCKSTAR_2013}.

The disagreements are concentrated at satellite boundaries. Comparison projects find that different finders recover the same satellites with similar central properties, but with masses that differ systematically, by amounts that depend on the satellite's position in its host \cite{Knebe_2011, Onions_2012, Knebe_2013}. The reason is that each finder makes this decision implicitly, through its algorithm's steps. A configuration-space finder separates two structures along an isodensity contour through the saddle point between them \cite{Springel_2001}. A phase-space finder gives a particle to the innermost structure in a phase-space metric \cite{Behroozi_ROCKSTAR_2013}. In both cases, unbinding removes the unbound particles. These decisions are not equivalent, and none of them is stated as a condition for checking a finished catalog. The disagreement persists in current finders: in a recent comparison on the FLAMINGO simulations, the number of well-resolved subhalos differs between finders by up to 20\% near $R_{200c}$ and diverges further towards host centers \cite{Forouhar_Moreno_2025}, and the differences in subhalo mass functions between \textsc{subfind}, \textsc{rockstar} and \textsc{ahf} have been traced almost entirely to how particles are assigned to halos \cite{Graus_2018}. History-based finders settle contested particles by their past. \textsc{hbt+}, its successor \textsc{hbt-herons} \cite{Han_HBTplus_2018, Forouhar_Moreno_2025} and \textsc{subfind-hbt} \cite{Springel_2021} keep a contested particle in the subhalo it belonged to at earlier snapshots, as long as it remains bound to it. \textsc{compaso} \cite{Hadzhiyska_COMPASO_2022} instead assigns particles competitively between neighboring halos, without unbinding. A particle moves to a newly found halo if its enclosed density there exceeds that in its current halo by a fixed factor, motivated by the tidal radius. These rules improve tracking and deblending, but each is still applied in a fixed order of processing, and none states a condition that every particle's assignment satisfies at the end.

Game theory offers a language for exactly this kind of problem: many agents, each choosing a group, where whether a group accepts an agent depends on who else belongs to it \cite{Nash_1950, Myerson_1991}. In a coalition-formation (hedonic) game, each player's payoff depends only on the group it joins, and a partition is stable if no player can move to a group it prefers that would accept it \cite{Banerjee_2001, Bogomolnaia_Jackson_2002, Chalkiadakis_2011}. Subhalo membership has this structure. A particle prefers the innermost structure to which it is bound; whether a satellite admits it depends, through the satellite's potential and tidal radius, on the satellite's other members. A catalog is then an equilibrium of the game if every particle is admitted by its structure and none would be admitted by a structure it ranks higher. This formulation yields three things that the step-by-step description of an algorithm does not: an explicit membership rule, a certificate that, for any catalog, counts the particles that violate it, and the question of whether the equilibrium is unique.

In this paper we:

\begin{enumerate}
    \item state an explicit membership rule, based on binding to a structure's own members and on the tidal radius, and formulate it as the Nash equilibrium of a game among particles (Section~\ref{sec:Equilibrium})
    \item present \textsc{c-subfind}, an algorithm that reaches this equilibrium for the particles of a \textsc{fof} group (Section~\ref{sec:Methodology})
    \item introduce diagnostics that do not take any finder as the truth: the equilibrium certificate, a test of equilibrium selection, a finder-neutral test of the fate of contested material, and the smoothness of satellite mass histories (Section~\ref{sec:Diagnostics})
    \item apply them to 24 hosts from three IllustrisTNG simulations, comparing \textsc{c-subfind} with \textsc{subfind} and \textsc{rockstar} (Sections~\ref{sec:Simulations} and \ref{sec:Results})
    \item compare \textsc{c-subfind}, on a cluster from the Symphony zoom-in simulations, with the particle-tracking finder \textsc{symfind} and with \textsc{rockstar} and \textsc{consistent-trees}, at $z=0$ and over 4.9\,Gyr of mass histories (Section~\ref{sec:Symphony})
\end{enumerate}

Section~\ref{sec:Summary} summarizes the results. The appendices present the equivalence between the equilibrium conditions and the Nash condition, the choice of the release factor, the \textsc{rockstar} setup, and the per-host results.


\section{\label{sec:Equilibrium} Subhalo membership as an equilibrium}

Every subhalo finder must decide, particle by particle, whether a particle belongs to a satellite, to its host, or to neither. In most finders, this decision is made implicitly by the steps of the algorithm, so that the resulting membership, and hence the subhalo mass, differs between finders that agree on which subhaloes exist \cite{Knebe_2011, Onions_2012, Knebe_2013}. Here we state the membership rule explicitly, express it as the equilibrium condition of a game among particles, and design the algorithm of Section~\ref{sec:Methodology} to reach that equilibrium. This section gives the physical basis of the rule and its mathematical form.


\subsection{\label{sec:Depth} Satellites are coherent orbits, not deep potential wells}

The potential well of a host halo is far deeper than that of any of its satellites. For a host of $M_{200c}\simeq 4\times10^{13}\,{\rm M}_\odot$, the circular velocity at $R_{200c}$ is $V_{200}\approx 480\,{\rm km\,s^{-1}}$, whereas its satellites have maximum circular velocities of $\sim 50$--$150\,{\rm km\,s^{-1}}$; the host's potential is therefore 10--100 times deeper. Measured in absolute energy, almost every particle is more tightly bound to the host than to its own satellite: in the most massive host in our pilot sample, this holds for 14\% of all particles, about three-quarters of all satellite members (Section~\ref{sec:Results}). A rule that assigns each particle to the structure that binds it most tightly would therefore dissolve every satellite. What makes a satellite a physical object is that its members orbit \emph{its} center, within the region where its own gravity dominates over the tidal field of the host. Membership must accordingly be defined in the frame of the satellite and limited by the tide; the two ingredients are made precise below.


\subsection{\label{sec:Binding} Binding to a structure}

Let a structure $S$ (the host or a satellite) consist of particles $j\in S$ with masses $m_j$, positions $\mathbf{x}_j$ and velocities $\mathbf{v}_j$, centre of mass $\mathbf{X}_S$ and bulk velocity $\mathbf{V}_S$. The specific energy of a particle $i$ relative to $S$ is

\begin{equation}
    E_i(S) = \frac{1}{2}\left|\mathbf{v}_i-\mathbf{V}_S+H(z)\,(\mathbf{x}_i-\mathbf{X}_S)\right|^2 + \Phi_S(\mathbf{x}_i)
    \label{eq:energy}
\end{equation}

\begin{equation}
    \Phi_S(\mathbf{x}) = -G\sum_{j\in S} m_j\,\phi\!\left(|\mathbf{x}-\mathbf{x}_j|;\epsilon\right)
    \label{eq:potential}
\end{equation}

where $H(z)$ adds the Hubble flow to the peculiar velocities, $\phi$ is the softened gravitational kernel of the simulation with softening length $\epsilon$, and separations follow the minimum-image convention of Eq.~(\ref{Delta_x}). The potential is generated by the members of $S$ only: a subhalo is a \emph{self-bound} object, so its binding is measured against its own mass. Particle $i$ is bound to $S$ if $E_i(S)<0$.


\subsection{\label{sec:Jacobi} The tidal (Jacobi) radius}

A satellite of mass $m$ at distance $R$ from the center of a host with enclosed mass profile $M_h(<R)$ can retain particles only within its Jacobi radius

\begin{equation}
    r_J = R\left[\frac{m}{(3-\gamma)\,M_h(<R)}\right]^{1/3},
    \gamma \equiv \left.\frac{{\rm d}\ln M_h}{{\rm d}\ln R}\right|_R 
    \label{eq:rJ}
\end{equation}

at which the differential pull of the host across the satellite, together with the centrifugal term of its orbit, balances the satellite's own gravity \cite{King_1962, Tormen_Diaferio_Syer_1998, Binney_Tremaine_2008}. For a point-mass host ($\gamma=0$), Eq.~(\ref{eq:rJ}) reduces to the Hill radius $R\,(m/3M_h)^{1/3}$; the $\gamma$ term accounts for the extended mass distribution of the host. Beyond $r_J$, the orbit of a particle about the satellite is no longer protected: the particle drifts out through the Lagrange points and joins a tidal stream. The true zero-velocity surface is not spherical, extending to about two-thirds of $r_J$ perpendicular to the direction of the host; Eq.~(\ref{eq:rJ}) is the standard spherical approximation used by tidal-radius finders \cite{Knollmann_2009}. The satellite mass $m$ entering Eq.~(\ref{eq:rJ}) is the mass of its current members, so that $r_J$ and the membership are determined together. Eq.~(\ref{eq:rJ}) is the circular-orbit form evaluated at the satellite's current distance $R$, so on an eccentric orbit $r_J$ follows the orbital phase: it shrinks towards pericentre and grows again on the way out, when the satellite can reclaim loosely bound material that is still bound to it (Section~\ref{sec:Symphony}). A tidal radius using the instantaneous angular velocity of the orbit \cite{King_1962}, or one evaluated at pericentre, would reduce this dependence but requires the orbit; Eq.~(\ref{eq:rJ}) uses only the current snapshot.


\subsection{\label{sec:Game} The membership game}

We formulate membership as a game in which each particle is a player. Particle $i$ chooses a structure $s_i\in\{h, c_1,\dots,c_K, f\}$: the host $h$, one of the satellites $c_k$, or the fuzz $f$ of particles bound to no structure. A strategy profile $\mathbf{s}=(s_1,\dots,s_N)$ defines the partition, with members $C_k(\mathbf{s})=\{j: s_j=c_k\}$ of satellite $k$.

\subsubsection{Admission}

Satellite $c$ admits particle $i$ if

\begin{equation}
    A_\lambda(i,c):\quad E_i(c)<0 \quad\text{and}\quad |\mathbf{x}_i-\mathbf{X}_c| < \lambda\, r_J(c)
    \label{eq:admission}
\end{equation}

where $\lambda=1$ for a particle joining $c$, and $\lambda=\lambda_{\rm rel}\ge1$ for a particle that is already a member (see below). A particle that belongs to a larger satellite $b$ is admitted by a smaller satellite $c$ only if it also lies within the Jacobi radius of $c$ computed in the mass profile of $b$, which handles embedded substructure. The host admits $i$ if $E_i(h)<0$, and the fuzz admits every particle.

\subsubsection{Preferences}

Among the structures that admit it, a particle ranks

\begin{equation}
    c_{\rm smaller} \succ c_{\rm larger} \succ h \succ f
    \label{eq:preference}
\end{equation}

i.e.\ it belongs to the innermost structure to which it is bound. This is the convention of hierarchical finders, and Section~\ref{sec:Depth} shows that it is necessary: a ranking by absolute binding energy would always favor the host.

\subsubsection{Payoff and equilibrium}

The payoff of particle $i$ is $u_i(\mathbf{s})=\rho_i(s_i)$, the rank of its structure in Eq.~(\ref{eq:preference}), if that structure admits it, and $u_i=-\infty$ otherwise. A partition $\mathbf{s}^*$ is a Nash equilibrium \cite{Nash_1950, Myerson_1991} if no particle can increase its payoff by changing only its own choice,

\begin{equation}
    u_i(\mathbf{s}^*) \ge u_i(s_i', \mathbf{s}^*_{-i}) \qquad \forall\, i,\ \forall\, s_i'
    \label{eq:nash}
\end{equation}

With the payoffs above, Eq.~(\ref{eq:nash}) is equivalent to two conditions on the partition (Appendix~\ref{app:GameTheory}):

\begin{itemize}
    \item[(E1)] every particle is admitted by its own structure: satellite members are bound to their satellite and lie within $\lambda_{\rm rel}r_J$, and host members are bound to the host
    \item[(E2)] no structure that a particle ranks higher would admit it
\end{itemize}

Because whether a structure admits a particle depends, through $E_i$ and $r_J$, on all other members, membership is a fixed-point problem rather than a sequence of independent decisions. The game-theoretic formulation supplies the appropriate stability concept, an individually stable partition of a coalition-formation game with admission constraints \cite{Banerjee_2001, Bogomolnaia_Jackson_2002}, equivalently a Nash equilibrium with the payoffs above (Appendix~\ref{app:GameTheory}); a means of verifying it, by enumerating every unilateral deviation (Section~\ref{sec:Diagnostics}); and the question of uniqueness, i.e.\ whether different starting partitions reach the same equilibrium. Whether an equilibrium exists and is reached is not taken from game theory, which guarantees neither for general hedonic games, but is verified for each catalog by the certificate (Appendix~\ref{app:GameTheory}). We stress that payoffs are not shared, so the game is not cooperative in the transferable-utility sense, and that the equilibrium is not one of the utility $-E$, which by the argument of Section~\ref{sec:Depth} would dissolve the satellites.

\subsubsection{Release factor}

With $\lambda_{\rm rel}=1$, joining and staying are governed by the same radius and Eq.~(\ref{eq:nash}) is a standard Nash equilibrium. With $\lambda_{\rm rel}>1$, an incumbent member is kept out to $\lambda_{\rm rel} r_J$ (hysteresis), and the game admits a band of equilibria that differ in the shell $r_J<r<\lambda_{\rm rel}r_J$. We adopt $\lambda_{\rm rel}=1$: material in that shell is lost faster than satellite material of the same binding energy in every host we examined (Appendix~\ref{app:ReleaseFactor}), and the equilibrium is then essentially unique (Section~\ref{sec:Results}).


\subsection{\label{sec:DensityVsTidal} Density contours and the tidal radius}

Configuration-space finders such as \textsc{subfind} \cite{Springel_2001} bound a satellite by the isodensity contour through the saddle point that separates it from its host. That threshold is a density level applied in every direction around the satellite, whereas the tidal radius of Eq.~(\ref{eq:rJ}) is set by gravity. The two criteria are physically distinct and, in general, draw different boundaries: where the tide is weak, the bound region extends well beyond the density contour. This difference is the origin of the systematic disagreements between finders at satellite boundaries \cite{Muldrew_2011, Onions_2012, Han_HBTplus_2018}, and Section~\ref{sec:Results} measures it and asks which boundary the subsequent dynamics confirm.


\section{\label{sec:Methodology} Methodology}

\begin{figure}
    \centering
    \includegraphics[width=0.49\textwidth]{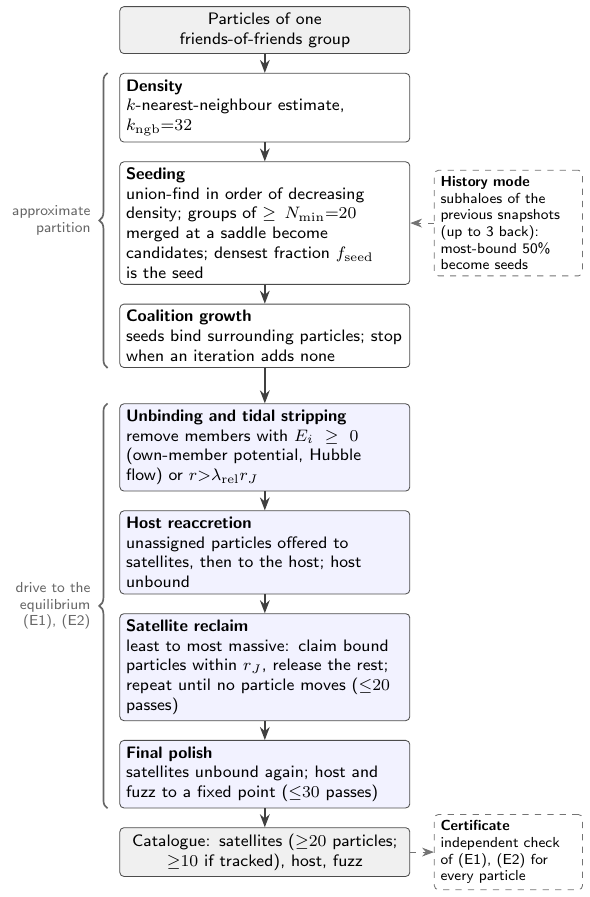}
    \caption{
    The \textsc{c-subfind} pipeline. Seeding and coalition growth (Sections~\ref{sec:Initialization of Candidate Coalitions}--\ref{sec:Competitive Coalition Growth}) produce a first partition; unbinding, tidal stripping, reaccretion, reclaim, and the final polish (Sections~\ref{sec:Hierarchical Potential Evaluation and Unbinding}--\ref{sec:Final Host Reaccretion and Unbinding}) drive it to the equilibrium of Section~\ref{sec:Equilibrium}. In history mode (Section~\ref{sec:History}), subhaloes of the previous snapshot are carried forward as additional seeds.
    }
    \label{fig:flowchart}
\end{figure}

The algorithm constructs, for the particles of one \textsc{fof} group, a partition that satisfies the equilibrium conditions (E1) and (E2) of Section~\ref{sec:Game}. It proceeds in two parts. A fast first part builds an approximate partition: density peaks provide seeds (Section~\ref{sec:Initialization of Candidate Coalitions}), and the seeds grow by binding the surrounding particles (Section~\ref{sec:Competitive Coalition Growth}). A second part then drives this partition to the equilibrium: members that are unbound or beyond the tidal radius are removed (Section~\ref{sec:Hierarchical Potential Evaluation and Unbinding}), and the satellites reclaim, in order of increasing mass, the particles that they admit, until no particle moves (Section~\ref{sec:Final Host Reaccretion and Unbinding}). Whether the end state is an equilibrium is verified independently, particle by particle (Section~\ref{sec:Diagnostics}). All parameters are listed in Table~\ref{tab:params}.


\subsection{\label{sec:Simulation Data and Preprocessing} Simulation Data and Preprocessing}

We apply the subhalo identification framework to the dark-matter particles of individual \textsc{fof} groups extracted from cosmological simulations (Section~\ref{sec:Simulations}). For each simulation snapshot, particle positions, velocities, masses, and persistent particle identifiers constitute the primary inputs to the identification pipeline. All calculations are performed in physical units (Mpc, km\,s$^{-1}$, M$_\odot$) after converting the simulation outputs from comoving code units; the Hubble flow enters through Eq.~(\ref{eq:energy}).

To construct local particle environments, we use a $k$-dimensional tree (KD-tree) based nearest-neighbor search \cite{Bentley_1975}. For each particle, the $k_{\rm ngb}$ nearest neighbors are identified and used for local density estimation and the construction of the initial topological structure.

Periodic boundary conditions are applied to pairwise particle separations using the minimum-image convention. The particle coordinates are retained in their original simulation-box positions and are not wrapped, mirrored, or duplicated. For a simulation box of size $L_{\rm box}$, the periodic displacement along one coordinate is defined as

\begin{equation}
    \Delta x_{\rm PBC}
    =
    \Delta x
    -
    L_{\rm box}
    \operatorname{round}
    \left(
    \frac{\Delta x}{L_{\rm box}}
    \right), \
    \Delta x=x_i-x_j
    \label{Delta_x}
\end{equation}

with equivalent expressions for the other spatial dimensions. The resulting minimum-image separations are used in the spatial and gravitational calculations involving particle pairs.

For the nearest-neighbor search, a periodic KD-tree is constructed with the simulation box size as the periodic domain; for the tree only, coordinates are wrapped into $[0, L_{\rm box})$, as periodic KD-trees require, so that groups straddling the box boundary are handled correctly. This ensures that particles separated by a simulation-box boundary are treated as part of the periodic geometry when constructing their local neighborhoods. The selected host-halo particle set is used as the input to this search.

Following the initial density-based identification, hierarchical spatial trees are constructed for the gravitational calculations. These trees provide an efficient representation of the selected particle distributions, while the particle-to-particle and particle-to-node separations used during potential evaluation are calculated using the same minimum-image convention.


\subsection{\label{sec:Initialization of Candidate Coalitions} Seeding}

Seeds are the densest parts of local density peaks; their boundaries are decided later by binding and the tide, not by density. For each particle a density is estimated from its $k_{\rm ngb}=32$ nearest neighbors with the cubic-spline kernel \cite{Silverman_1986, Springel_2001},

\begin{equation}
    \rho_i=\frac{8}{\pi h_i^3}\sum_{j\in\mathcal N_i} m_j\, W\!\left(\frac{d_{ij}}{h_i}\right)
    \label{eq:rho_i}
\end{equation}    
\begin{equation}    
    W(u)=
    \begin{cases}
    1-6u^2+6u^3 & 0\le u<\tfrac12,\\
    2(1-u)^3 & \tfrac12\le u\le1,\\
    0 & u>1
    \end{cases}
    \label{eq:density}
\end{equation}

where $\mathcal N_i$ are the neighbors of $i$, $h_i$ is the distance to the farthest of them, and $d_{ij}$ is the minimum-image separation of Eq.~(\ref{Delta_x}).

Particles are then processed in order of decreasing density with a union-find structure \cite{Tarjan_1975}. A particle without a processed neighbor starts a new group; a particle with processed neighbors in one group joins it; a particle whose processed neighbors belong to several groups is a saddle point, at which the groups merge into the largest. Every group of at least $N_{\rm min}=20$ particles that is merged away at a saddle is recorded as a candidate, as are the groups that survive to the end. Candidates are processed from the smallest to the largest. Each keeps only particles not claimed by a smaller candidate, and its densest fraction $f_{\rm seed}$ becomes a seed, with $f_{\rm seed}=0.9$, $0.7$ and $0.5$ for candidates with fewer than 50, fewer than 200, and more particles. The largest seed belongs to the host. Particles outside the seeds remain unassigned.


\subsection{\label{sec:Competitive Coalition Growth} Coalition growth}

The seeds grow iteratively. In each iteration, every unassigned particle $i$ is evaluated against the host and against the satellites near it, with the energy of Eq.~(\ref{eq:energy}) relative to each structure's current members. A satellite $c$ may claim particle $i$ only if, at the position of $i$, the self-gravity of $c$ exceeds the tidal potential of the host, i.e.\ if $i$ lies within the tidal surface of $c$. Among the satellites that may claim it and to which it is bound, the particle joins the one that binds it most tightly; if no satellite claims it, it joins the host if it is bound to the host, and otherwise remains unassigned. Masses, centers of mass and bulk velocities are updated after each iteration, and the iterations stop when no particle is added.

Satellites are given the first claim because a particle within a satellite's tidal surface and bound to it is, by the argument of Section~\ref{sec:Depth}, almost always also bound to the host; offering it to the host first would allow the host to absorb satellite material. Growth produces only an approximate partition: claims are made against provisional members, and nothing removed later can rejoin a satellite. The equilibrium is reached in the following stages.


\subsection{\label{sec:Hierarchical Potential Evaluation and Unbinding} Unbinding and tidal stripping}

Each satellite is unbound iteratively: the energies of its members relative to the satellite (Eq.~\ref{eq:energy}) are computed, particles with $E_i>0$ are removed, and the potential, center of mass, and bulk velocity are updated, until all members are bound \cite{Springel_2001}. Members beyond the Jacobi radius of the satellite (Eq.~\ref{eq:rJ}) are then removed, with $r_J$ recomputed from the satellite's current mass and its distance from the host center, defined as the host's potential minimum. Satellites left with fewer than $N_{\rm min}=20$ particles are dissolved; in history mode, a satellite continuing an existing track survives down to $N_{\rm track}=10$ particles. This stage enforces condition (E1) for the satellites.

The potentials are computed with a Barnes--Hut octree \cite{Barnes_Hut_1986} with opening angle $\theta=0.5$, a multipole expansion of the node potentials, and the softened kernel of the simulation; between full rebuilds, the potential of the removed particles is subtracted. This replaces the tidal survival ratio of the submitted version, which was found to have no effect in practice.


\subsection{\label{sec:Final Host Reaccretion and Unbinding} Reaccretion, reclaim and polish}

\subsubsection{Host reaccretion}

Particles left unassigned are offered first to the surviving satellites (using the same admission rule as in growth) and then to the host, which takes those bound to it; the host is then iteratively unbound. This enforces condition (E2) for the host: no particle bound to the host remains in the fuzz.

\subsubsection{Satellite reclaim}

Growth and unbinding leave two kinds of deviation from equilibrium: bound satellite material assigned to the host or to the fuzz during growth, and shifts in satellite centers and tidal radii caused by unbinding. Reclaim removes them. The satellites are visited from the least to the most massive. Each claims every particle within its Jacobi radius that is bound to it, from the host, the fuzz, or a larger satellite (in which case the particle must also lie within the Jacobi radius of the smaller satellite computed in the mass profile of the larger one), and releases members that are unbound or beyond $\lambda_{\rm rel}r_J$. Released particles go to the host if bound to it and to the fuzz otherwise. The pass is repeated until no particle changes structure (at most 20 passes; a particle that changes structure four times is frozen in its current structure; this affected 1--52 particles in 8 of the 23 relaxed hosts and up to $1.5\times10^4$ in one reclaim of the merging host, Appendix~\ref{app:GameTheory}). In the language of Section~\ref{sec:Game}, reclaim is the better-response dynamics of the game: each move is a particle moving to a higher-ranked structure that admits it, or leaving one that no longer does, and its fixed point satisfies (E1) and (E2) for the satellites.

\subsubsection{Final polish}

The final unbinding of the host changes its potential, and with it the energies of particles near the host--satellite boundary. The satellites are therefore unbound once more to convergence, and the host is brought to a fixed point together with the fuzz: particles bound to the host join it, and unbound host members leave it, until neither changes. When more than 1\% of a structure's members are unbound, only the most unbound quarter of them is removed per pass, so that a frame distorted by the unbound particles themselves does not remove genuine members. This rule, like the order in which satellites are visited, changes the path to the fixed point but not the conditions the fixed point must satisfy; whether the end state depends on the path is tested by starting the stabilisation stages from other partitions (Sections~\ref{sec:Selection} and \ref{sec:ResSelection}). The fixed point is iterated until no particle changes, with a safeguard of 30 passes; the relaxed hosts of our sample converge within six passes, and the merging host TNG300-1-Dark halo 90 within 16.

All centers used in these frames are computed with minimum-image offsets, so that haloes crossing the periodic boundary are treated like any other.


\subsection{\label{sec:History} History mode}

In history mode, the subhaloes found at the previous snapshot (searched up to three snapshots back) are carried forward. For each, the most-bound half of its members (at least 20 particles) that are present in the current group are injected as an additional seed, and the subhalo keeps a persistent identifier. Two tracked subhaloes are merged when the phase-space distance of their cores, $\Delta x/\sigma_x+\Delta v/\sigma_v$ in units of the core's position and velocity dispersions, falls below 2, following \textsc{\textsc{hbt+}} \cite{Han_HBTplus_2018}. Subhaloes are linked across snapshots through their most-bound cores (10\% of the members, between 10 and 100 particles), with a link requiring that at least half of a core be recovered in each snapshot. The central is followed in the same way. In a previous catalog, the central is the structure that holds most of the previous central's core (its most-bound 10\%). As a merger tree follows its main branch rather than the largest structure, only if that structure has fallen below a tenth of the largest does the largest take over. Without this rule, a host that is joined by a halo of nearly equal mass can lose the role of central to it for a few snapshots and be truncated as its satellite (Section~\ref{sec:Symphony}), a known ambiguity of major mergers, in which finders disagree on which halo is the host \cite{Behroozi_MajorMergers_2015}. In the TNG, the previous central is always the largest structure, and the rule changes nothing. For TNG100-1-Dark halo 323, the catalogs at all five snapshots are identical, particle by particle, with and without it. For TNG300-1-Dark halo 90, at least 99.995\% of the particles keep their assignment at every snapshot, and no subhalo changes by more than 1\%.

History mode improves the continuity of identities and recovers satellites near the resolution limit that density seeding alone misses; it changes neither the membership rule nor the equilibrium conditions, and the main results do not depend on it (Section~\ref{sec:Results}).


\subsection{\label{sec:Subhalo Classification and Catalog Construction} Subhalo Classification and Catalog Construction}

Following the iterative binding, tidal refinement, and reaccretion stages, the surviving bound structures are assembled into the final subhalo catalog. Each surviving coalition is assigned a unique subhalo identifier, and its global physical properties are computed using the set of gravitationally bound member particles.

For every subhalo candidate, the total bound mass is computed as

\begin{equation}
    M_{\mathrm{sub}}
    =
    \sum_{i=1}^{N_{\mathrm{bound}}}
    m_i 
    \label{M_sub}
\end{equation}

where \(N_{\mathrm{bound}}\) denotes the number of particles that remain gravitationally bound following the iterative refinement procedure.

The center-of-mass position of each subhalo is computed as

\begin{equation}
    \mathbf{x}_{\mathrm{cm}}
    =
    \frac{
    \sum_i m_i \mathbf{x}_i
    }
    {
    \sum_i m_i
    }
    \label{SubhaloCM}
\end{equation}

while the bulk velocity is determined from the mass-weighted average velocity of the bound particles,

\begin{equation}
    \mathbf{v}_{\mathrm{bulk}}
    =
    \frac{
    \sum_i m_i \mathbf{v}_i
    }
    {
    \sum_i m_i
    }
    \label{SubhaloBulk}
\end{equation}

The internal kinematic state of the subhalo is characterized through the one-dimensional velocity dispersion,

\begin{equation}
    \sigma_v
    =
    \sqrt{
    \frac{1}{3M_{\mathrm{sub}}}
    \sum_i
    m_i
    \left|
    \mathbf{v}_i
    -
    \mathbf{v}_{\mathrm{bulk}}
    \right|^2
    }
    \label{SubhaloDisp}
\end{equation}

which provides a measure of the dynamical temperature of the bound structure \cite{Binney_Tremaine_2008}.

To facilitate direct comparison with modern cosmological simulation catalogs, we additionally compute a proxy for the most-bound particle, along with the maximum circular velocity and the corresponding radius. The circular velocity profile is obtained from the enclosed mass distribution according to

\begin{equation}
    V_{\rm circ}(r)
    =
    \sqrt{
    \frac{
    G M_{\rm enc}(r)
    }
    {r}
    }
    \label{Vcirc}
\end{equation}

where \(M_{\rm enc}(r)\) denotes the mass enclosed within radius \(r\). The maximum value of this profile defines the characteristic velocity scale

\begin{equation}
    V_{\rm max}
    =
    \max
    \left[
    V_{\rm circ}(r)
    \right]
    \label{Vmax}
\end{equation}

while the radius at which this maximum occurs defines \(R_{V_{\rm max}}\).

To suppress unresolved fluctuations and numerical artifacts, only structures containing at least \(N_{\mathrm{min}}=20\) bound particles are retained in the final catalog, or \(N_{\rm track}=10\) for structures continuing a track in history mode \cite{Knebe_2011, Onions_2012}. Structures failing this criterion are classified as unresolved transient features and excluded from further analysis. The resulting catalog, therefore, consists of gravitationally self-bound and tidally surviving subhaloes identified through a staged combination of density-based seeding, competitive coalition growth, hierarchical gravitational refinement, and delayed host reconstruction. Within the coalition-based interpretation, the final catalog may be viewed as a collection of dynamically stabilized coalitions whose memberships have emerged through successive energetic interactions and iterative gravitational refinement.


\subsection{\label{sec:Computational Complexity} Numerical methods and cost}

The energies that decide membership are sums over the members of a structure. Evaluated directly, $N_t$ particles against a structure of $N_s$ members cost $N_tN_s$ pair evaluations, which grows as the square of the host's particle number. For each such evaluation,\textsc{c-subfind} estimates the cost of a direct sum and of a Barnes--Hut tree from rates measured during the run, and uses the cheaper; during growth, the host only gains particles, so its tree is kept between iterations and newly assigned particles are added by direct summation until they exceed 10\% of the tree's members. The tree reproduces the direct potential to a relative accuracy of $\sim10^{-5}$, and on a host of $7.9\times10^5$ particles the catalog obtained with automatic solver choice is identical to the all-direct one (no particle assigned differently). The octree construction and the union-find of the seeding stage are compiled with Numba \cite{Lam_2015} and reproduce the original implementations exactly.

With these choices, each pass over the particles costs approximately $N\log N$ (direct sums are used only where they are cheaper, for structures of up to a few thousand members), and the number of passes is bounded (Table~\ref{tab:params}), so that the cost per snapshot grows close to $N\log N$. A host of $7.9\times10^5$ particles takes 375\,s on 55 cores (1\,693\,s without the optimizations, with identical results), and a host of $1.6\times10^6$ particles takes about 800\,s. Density estimation, potential evaluation, and unbinding are parallelized with Numba threads on shared memory; each \textsc{fof} group is processed independently. The catalog does not depend on the number of threads: every parallel loop evaluates each particle's sum independently, and runs with different thread counts give identical catalogs. The compiled kernels use fast floating-point arithmetic, which lets the compiler reorder operations for the vector instructions of a given processor; on a different processor type this moved 1--4 particles at the edges of small satellites in our tests, and compiling without it removes the dependence.

\begin{table*}
\caption{\label{tab:params} Parameters of \textsc{c-subfind} used throughout this work.}
\begin{ruledtabular}
\begin{tabular}{lll}
Parameter & Value & Role \\
\hline
$k_{\rm ngb}$ & 32 & neighbours for the density estimate \\
$N_{\rm min}$ & 20 & minimum particles of a new structure \\
$N_{\rm track}$ & 10 & minimum particles of a tracked structure \\
$f_{\rm seed}$ & 0.9 / 0.7 / 0.5 & seed fraction ($<50$ / $<200$ / larger) \\
$\lambda_{\rm rel}$ & 1.0 & release radius in units of $r_J$ \\
$\theta$ & 0.5 & tree opening angle \\
Reclaim & $\le20$ passes & until no particle moves \\
Polish & quarter per pass, $\le30$ passes & if $>1\%$ of members unbound \\
History look-back & 3 snapshots & search for prior subhaloes \\
History seed & 50\% (min.\ 20) & most-bound part of a prior subhalo \\
Track core & 10\% (10--100) & most-bound particles linking tracks \\
Merge criterion & $<2$ & core phase-space distance (\textsc{hbt+}) \\
\end{tabular}
\end{ruledtabular}
\end{table*}


\section{\label{sec:Simulations} Simulations and data}


\subsection{\label{sec:TNG} The IllustrisTNG simulations}

We use the dark-matter-only versions of the IllustrisTNG simulations \cite{Nelson_TNGPDR_2019, Pillepich_TNGStellarMass_2018, Springel_2017, Nelson_GalaxyColor_2018, Marinacci_2018, Naiman_2018, Nelson_TNGPDR_2019, Pillepich_TNG50_2019}, evolved with the moving-mesh code \textsc{arepo} \cite{Springel_2010, Weinberger_AREPO_2020} under a Planck 2015 cosmology \cite{Planck}: $\Omega_{\rm m}=0.3089$, $\Omega_\Lambda=0.6911$, $\Omega_{\rm b}=0.0486$, $h=0.6774$, $\sigma_8=0.8159$ and $n_{\rm s}=0.9667$. Three boxes provide comparable particle numbers for hosts over three and a half decades in mass, and the lower-resolution realizations of TNG300 are used to test convergence (Table~\ref{tab:sims}).

\begin{table*}
\caption{\label{tab:sims} Dark-matter-only IllustrisTNG runs used in this work: comoving box size $L_{\rm box}$, number of particles $N_{\rm DM}$, particle mass $m_{\rm DM}$, Plummer-equivalent softening $\epsilon_{\rm DM}$ at $z=0$, and use.}
\begin{ruledtabular}
\begin{tabular}{lccccl}
Run & $L_{\rm box}$ [cMpc] & $N_{\rm DM}$ & $m_{\rm DM}$ [M$_\odot$] & $\epsilon_{\rm DM}$ [kpc] & Use \\
\hline
TNG50-1-Dark  & 51.7  & $2160^3$ & $5.4\times10^5$ & 0.29 & hosts $10^{11}$--$10^{12}\,{\rm M}_\odot$ \\
TNG100-1-Dark & 110.7 & $1820^3$ & $8.9\times10^6$ & 0.74 & hosts $10^{12}$--$10^{13.5}\,{\rm M}_\odot$ \\
TNG300-1-Dark & 302.6 & $2500^3$ & $7.0\times10^7$ & 1.48 & hosts $10^{13.5}$--$10^{14.5}\,{\rm M}_\odot$ \\
TNG300-2-Dark & 302.6 & $1250^3$ & $5.6\times10^8$ & 2.95 & resolution (Sec.~\ref{sec:Resolution}) \\
TNG300-3-Dark & 302.6 & $625^3$  & $4.5\times10^9$ & 5.90 & resolution (Sec.~\ref{sec:Resolution}) \\
\end{tabular}
\end{ruledtabular}
\end{table*}

Haloes are the \textsc{fof} (FoF) groups in the simulation, identified with a linking length $b=0.2$ times the mean interparticle separation \cite{Davis_1985}; each is processed independently using all dark-matter particles in the group. Host properties ($M_{200c}$, $R_{200c}$) are taken from the public group catalogs. We follow each host along the main progenitor branch of its central subhalo in the \textsc{SubLink} merger trees \cite{Rodriguez_Gomez_2015}, retaining only snapshots at which the progenitor is the central subhalo of its FoF group. We analyze the last five snapshots, 95--99, at $z=0.0485$, 0.0337, 0.0240, 0.0095, and 0, which span 0.68\,Gyr.


\subsection{\label{sec:Sample} Host sample}

Hosts are selected in bins of 0.5 dex in $M_{200c}$ from $10^{11}$ to $10^{14.5}\,{\rm M}_\odot$, each bin taken from the run that gives its hosts of order $10^6$ particles, so that satellites are resolved comparably at every host mass. To avoid conflating finder differences with ongoing major mergers, we require two standard indicators of a relaxed state \cite{Neto_2007}: a substructure fraction $f_{\rm sub}=1-M_{\rm central}/M_{\rm FoF}<0.1$, and a centre offset $x_{\rm off}=|\mathbf{X}_{\rm CM}-\mathbf{X}_{\rm pot}|/R_{200c}<0.07$, where $\mathbf{X}_{\rm CM}$ is the centre of mass of the group and $\mathbf{X}_{\rm pot}$ its potential minimum. These cuts also exclude hosts with massive satellites, where finders disagree most; the relaxed sample therefore measures the disagreement at satellite boundaries in typical hosts, and the merging host below illustrates how it grows in disturbed ones. In each bin we take the three relaxed hosts with particle numbers closest to $10^6$, and add three relaxed hosts of $M_{200c}\simeq10^{12}\,{\rm M}_\odot$ from TNG50-1-Dark and one deliberately unrelaxed host undergoing a major merger (TNG300-1-Dark halo 90, $f_{\rm sub}=0.47$, $x_{\rm off}=0.54$). Two hosts studied in detail in a pilot analysis, TNG300-1-Dark haloes 1000 and 401 ($3.9\times10^{13}$ and $1.0\times10^{14}\,{\rm M}_\odot$; halo 1000 does not pass the relaxation cuts, with $f_{\rm sub}=0.20$ and $x_{\rm off}=0.18$), are used for the choice of the release factor and the \textsc{rockstar} set-up (Appendices~\ref{app:ReleaseFactor} and \ref{app:Rockstar}) and are kept out of the sample. Halo 401 would otherwise be one of the three hosts in the highest mass bin, thereby contributing two. The sample has 24 hosts, 23 of them relaxed; it is listed in Table~\ref{tab:sample} (Appendix~\ref{app:PerHost}) together with the two pilot hosts.

\begin{figure*}
    \centering
    \includegraphics[width=\textwidth]{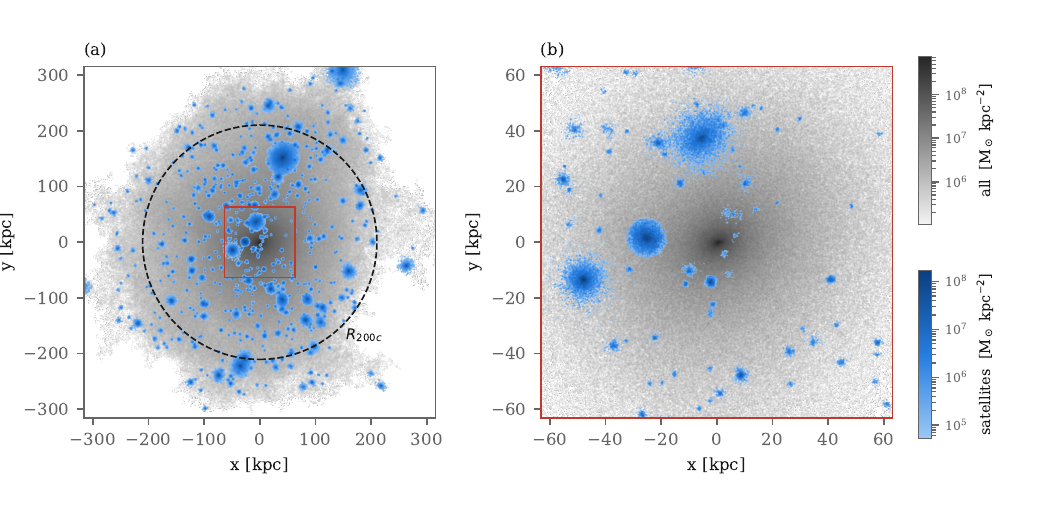}
    \caption{\textsc{c-subfind} decomposition of TNG50-1-Dark halo 231 at $z=0$, projected along $z$. (a) The \textsc{fof} group within $\pm1.5\,R_{200c}$ of the host center (its most-bound particle): projected density of all particles (grey) and of the particles of \textsc{c-subfind}'s 586 satellites with at least 20 particles (blue), every satellite particle shown. The dashed circle marks $R_{200c}$, and the square marks the region of panel (b). (b) The central $\pm0.3\,R_{200c}$ ($\pm63$\,kpc), on the same color scales. The maps are smoothed with a Gaussian of one pixel (0.9\,kpc in (a), 0.18\,kpc in (b)).}
    \label{fig:example}
\end{figure*}

Figure~\ref{fig:example} shows the\textsc{c-subfind} decomposition of one host of the sample, TNG50-1-Dark halo 231 ($M_{200c}=1.0\times10^{12}\,{\rm M}_\odot$, $2.1\times10^6$ particles).\textsc{c-subfind} finds 586 satellites with at least 20 particles, 333 of them with centers inside $R_{200c}$; they hold 6.8\% of the particles of the group, the central 92.7\% and the diffuse component 0.4\%. The largest satellite has 27\,238 particles ($1.5\times10^{10}\,{\rm M}_\odot$), and satellites of a few tens of particles are found to within about 10\,kpc of the host center in projection (Fig.~\ref{fig:example}b).

\subsection{\label{sec:Finders} Comparison finders}

\subsubsection{\textsc{subfind}}

We compare with the public \textsc{subfind} catalogs of the same runs \cite{Springel_2001, Dolag_2009}. \textsc{subfind} identifies candidate subhaloes as overdense regions bounded by the isodensity contour through a saddle point of the density field, and removes unbound particles from each candidate. Its particle membership is reconstructed from the group-ordered snapshot files and offset tables, so that both finders partition the same set of particles.

\subsubsection{\textsc{rockstar}}

We run \textsc{rockstar} \cite{Behroozi_ROCKSTAR_2013}, a phase-space finder, on the same particles at every snapshot, with a minimum output size of 20 particles, the force resolution set to the simulation softening, and periodic images disabled for the extracted haloes. \textsc{rockstar} assigns every particle of its \textsc{fof} groups to the innermost halo in phase space, and does not remove unbound particles from the membership; unbinding enters only its bound mass. We therefore compare with two versions: its raw particle membership, and a bound version in which each \textsc{rockstar} structure is unbound with Eq.~(\ref{eq:energy}) and structures left with fewer than 20 bound particles are dissolved (Appendix~\ref{app:Rockstar}).

\subsubsection{\textsc{symfind} and \textsc{rockstar} with consistent-trees}

To compare with a particle-tracking finder, and with \textsc{rockstar} as normally used with temporal linking, we use the Symphony suite of zoom-in simulations \cite{Nadler_SYMPHONY_2023}, which provides tracked particles for each host and its subhaloes together with the published catalogs of \textsc{symfind} \cite{Mansfield_SYMFIND_2024} and of \textsc{rockstar} with \textsc{consistent-trees} \cite{Behroozi_ROCKSTARCT_2013}. We use the host Halo\_042 of the LCluster suite, a cluster with $M_{200c}=3.4\times10^{14}\,{\rm M}_\odot$ (virial mass $4.0\times10^{14}\,{\rm M}_\odot$ in \textsc{rockstar}), simulated with a particle mass of $2.2\times10^8\,{\rm M}_\odot$ ($1.5\times10^8\,h^{-1}{\rm M}_\odot$) and a comoving softening of $1.2\,h^{-1}$\,kpc, in a cosmology with $\Omega_{\rm m}=0.3$, $\Omega_\Lambda=0.7$, $h=0.7$, $\sigma_8=0.85$ and $n_s=0.95$. Of its 200 snapshots, five store all particles ($z=4.0$, 2.0, 1.0, 0.5 and 0); the others store only the tracked particles of the host and of the haloes that fall into it. Symphony provides no \textsc{fof} groups, and we build the host's group at $z=0$ from the high-resolution particles with $b=0.2$: it has $1.8\times10^6$ particles, and 15 low-resolution particles lie within $R_{200c}$. With \textsc{c-subfind}'s central, the host has $f_{\rm sub}=0.24$ and $x_{\rm off}=0.22$: it is not relaxed, and a second cluster of nearly equal mass falls in over the last 2\,Gyr. Symphony's catalogs contain only haloes that have fallen into the host and once had at least 300 particles, so that the comparison is complete only above that peak mass.

\subsubsection{Units and resolution limit}

All finders are run with a minimum of 20 particles for a new structure.\textsc{c-subfind}, in history mode, continues to follow tracked subhaloes down to 10 particles; such remnants are excluded from all comparisons of abundance.


\section{\label{sec:Diagnostics} Diagnostics}

No finder is used as the truth. Each diagnostic below has its own judge: an explicit physical criterion (the equilibrium certificate), the algorithm's own consistency (equilibrium selection), or the subsequent motion of the particles, which no finder controls (the fate test and the mass histories). All diagnostics are applied in the same way to every finder.


\subsection{\label{sec:Certificate} Equilibrium certificate}

For any catalog, the certificate counts the particles that violate the equilibrium conditions of Section~\ref{sec:Game}. For every particle, the energy of Eq.~(\ref{eq:energy}) is computed relative to its own structure and to every structure that could admit it, with a tree code independent of the finder's own routines. A particle violates (E1) if it is a satellite member unbound from its satellite or beyond $\lambda_{\rm rel}r_J$, or a host member unbound from the host; it violates (E2) if a structure it ranks higher would admit it: a host member or fuzz particle bound to a satellite within that satellite's $r_J$, a fuzz particle bound to the host, or a satellite member admitted by a smaller satellite. A partition is a Nash equilibrium if and only if no particle violates either condition (Appendix~\ref{app:GameTheory}).

So that the count does not depend on particles with $E\simeq0$, violations are recounted with a margin on the normalized energy $e_i=E_i/|\Phi_i|$: a move counts only if $e_i<-\delta$, an unbound member only if $e_i>+\delta$, for $\delta=0$, $10^{-3}$ and $10^{-2}$. For \textsc{c-subfind}, a vanishing count is partly by construction, since the algorithm enforces the rule; the informative quantity is how, and how much, other finders violate it. Two further diagnostics locate the violations: their distribution in host-centric radius and among satellites, and their geometry around each satellite, i.e.\ their radius in units of $r_J$, their direction relative to the host and to the strongest neighboring satellite, and the local density contrast.


\subsection{\label{sec:Selection} Equilibrium selection}

To test whether the equilibrium is unique, the growth stage is skipped and the stabilisation stages (unbinding, tidal stripping, reaccretion, reclaim, polish) are started from a different partition, the \textsc{subfind} catalog of the same particles. We measure the fraction of particles assigned differently from \textsc{c-subfind}'s own catalog before and after. The stabilization stages can dissolve structures but do not create new ones, so the test concerns the boundaries of a given set of structures, not which structures are identified; it asks whether the particles' membership converges to the same fixed point from different starting points.


\subsection{\label{sec:Fate} Fate of contested material}

Where two finders disagree about a particle, the fate test asks which assignment the subsequent dynamics confirm. Satellites found by both finders at a snapshot $s_0$ are paired through their most-bound cores. The members of each pair are divided into material that both finders assign to the satellite (set C, agreed), material that only \textsc{c-subfind} assigns (A), and material that only the other finder assigns (B). At each of the following snapshots, the satellite is rebuilt as a finder-neutral remnant: the union of its core and the members that either finder assigns to it there, iteratively unbound with Eq.~(\ref{eq:energy}). A particle is retained if it is bound to the remnant, and, more strictly, if it is also within the remnant's Jacobi radius.

Disputed material lies at the satellite's edge and is less bound than average, so it would be lost faster even if correctly assigned. Each particle of A and B is therefore paired with the particle of C in the same satellite whose binding energy at $s_0$ is closest, and each set is compared with its own energy-matched control. A and B are further divided by their position at $s_0$, inside or beyond the remnant's $r_J$, each part with its own control. If a finder's extra material is retained, as agreed, as material of the same energy, that finder's assignment is confirmed; if it is lost faster, the material was not satellite material or was being stripped. The judge is binding to a remnant built from both finders' members over the following snapshots, so neither finder's boundary decides the outcome. We use $s_0=95$ and the four following snapshots.


\subsection{\label{sec:Tracks} Mass histories}

Both finders' catalogs are linked across snapshots by the same tracker. A satellite's core consists of its most-bound 10\% of members, between 10 and 100 particles, and a link to a later snapshot requires that at least half of the core be found in one structure there, allowing gaps of up to three snapshots. For each track with masses $M_k$ at successive snapshots, we compute the summed upward jump

\begin{equation}
    U=\sum_k \max\!\left[0,\ \ln\frac{M_{k+1}}{M_k}\right]
    \label{eq:U}
\end{equation}

which vanishes for a satellite whose mass decreases monotonically, as tidal stripping requires. We also count breaks (a track that is lost and then found again) and pericentre dips (a decrease of more than 30\% near pericentre, followed by a recovery).


\section{\label{sec:Results} Results and Discussion}

We apply the diagnostics of Section~\ref{sec:Diagnostics} to the 24 hosts of Table~\ref{tab:sample}, comparing \textsc{c-subfind} with \textsc{subfind} and with \textsc{rockstar}, the latter both with its raw membership and with the bound membership of Appendix~\ref{app:Rockstar}. The 23 relaxed hosts are summarised together; the merging host TNG300-1-Dark halo 90 is discussed separately (Section~\ref{sec:Merger}). Table~\ref{tab:results} collects the sample statistics, and the per-host values are given in Appendix~\ref{app:PerHost}. Unless stated otherwise, quantities refer to snapshot 99.

\begin{table*}
\caption{\label{tab:results} Sample statistics: median and interquartile range (in brackets) over the 23 relaxed hosts, the full range, and the merging host TNG300-1-Dark halo 90. Certificate: fraction of particles violating (E1) or (E2) at margin $\delta=10^{-3}$. Fate: bound retention after four snapshots of material assigned to a satellite by only one finder, minus that of its energy-matched agreed control (Section~\ref{sec:Fate}); for the comparison with bound \textsc{rockstar} the pooled value is also given: the retention difference over all contested particles of all relaxed hosts together, each particle counted once, with the number of particles $N$ in the set. For halo 90, a single host, the pooled value equals the value above it, and only $N$ is given. Selection: fraction of particles assigned differently from C-SUBFIND's own catalog after the stabilization stages are started from \textsc{subfind}'s partition. $U$: median over satellite tracks of the summed upward mass jump, Eq.~(\ref{eq:U}). Abundance: ratio of the numbers of satellites with $\geq50$ particles. Satellite mass: particles in satellites with $\geq20$ particles, C-SUBFIND relative to \textsc{subfind}, and bound \textsc{rockstar} relative to C-SUBFIND.}
\begin{ruledtabular}
\footnotesize
\begin{tabular}{llccc}
Diagnostic & Finder / comparison & Relaxed: median [IQR] & Relaxed: range & Halo 90 \\
\hline
Certificate & \textsc{c-subfind} & 0 [0, 0] & 0 & $1.7\times10^{-6}$ \\
 & \textsc{subfind} & 0.54\% [0.49, 0.77] & 0.27--0.93\% & 4.66\% \\
 & \textsc{rockstar}, raw & 9.2\% [7.2, 10.0] & 4.9--18.8\% & 22.9\% \\
 & \textsc{rockstar}, bound & 1.19\% [0.81, 1.48] & 0.35--2.84\% & 6.75\% \\
\hline
Fate vs \textsc{subfind} & \textsc{c-subfind} only & $-0.011$ [$-0.022$, $-0.002$] & $-0.032$ to $+0.022$ & $-0.052$ \\
 & \textsc{subfind} only & $-0.112$ [$-0.134$, $-0.091$] & $-0.176$ to $-0.022$ & $-0.107$ \\
Fate vs bound \textsc{rockstar} & \textsc{c-subfind} only & $-0.001$ [$-0.047$, $+0.013$] & $-0.246$ to $+0.177$ & $+0.049$ \\
 & \textsc{rockstar} only & $-0.185$ [$-0.213$, $-0.156$] & $-0.301$ to $-0.124$ & $-0.098$ \\
 & \textsc{c-subfind} only, pooled & $-0.011$ ($N=24\,002$) & & ($N=298\,804$) \\
 & \textsc{rockstar} only, pooled & $-0.197$ ($N=262\,370$) & & ($N=180\,154$) \\
\hline
Selection & from \textsc{subfind}'s partition & 0.038\% [0.025, 0.049] & 0.013--0.104\% & 0.45\% \\
Mass histories, $U$ & \textsc{c-subfind} & 0 (18 of 23 hosts) & 0--0.006 & 0 \\
 & \textsc{subfind} & 0.059 [0.056, 0.065] & 0.039--0.072 & 0.070 \\
\hline
Abundance ($\geq50$) & \textsc{c-subfind} / \textsc{subfind} & 0.97 [0.94, 1.00] & 0.87--1.04 & 1.00 \\
Satellite mass & \textsc{c-subfind} vs \textsc{subfind} & $-0.7\%$ [$-2.3$, $+1.5$] & $-6.2$ to $+5.3\%$ & $+10.8\%$ \\
 & bound \textsc{rockstar} vs \textsc{c-subfind} & $+18\%$ [$+13$, $+26$] & $+8.5$ to $+56\%$ & $-1.9\%$ \\
Matching & satellites matched (bound RS) & 98.7\% [98.0, 99.1] & 97.4--100\% & 98.5\% \\
 & particles assigned differently & 1.6\% [1.0, 2.0] & 0.4--4.5\% & 11.1\% \\
\end{tabular}
\end{ruledtabular}
\end{table*}


\subsection{\label{sec:ResCertificate} Equilibrium certificate}

\begin{figure}
    \centering
    \includegraphics[width=\columnwidth]{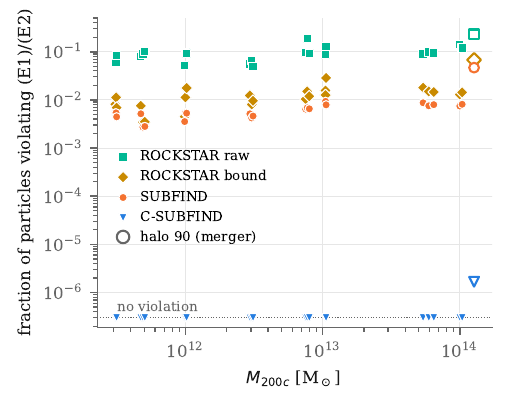}
    \caption{Equilibrium certificate for the 24 hosts: fraction of particles violating (E1) or (E2) at margin $\delta=10^{-3}$, against host mass, for \textsc{subfind}, \textsc{rockstar} (raw and bound membership) and \textsc{c-subfind}. \textsc{c-subfind}'s catalogs have no violations in the relaxed hosts and are shown at the bottom of the axis; the open symbols mark the merging host TNG300-1-Dark halo 90.}
    \label{fig:certificate}
\end{figure}

\textsc{c-subfind}'s catalogs satisfy the equilibrium conditions exactly in all 23 relaxed hosts: no particle is unbound from its structure or outside its tidal radius, and none is admitted by a structure it ranks higher (Table~\ref{tab:results}, Fig.~\ref{fig:certificate}). This holds at every margin $\delta$, for hosts from $3\times10^{11}$ to $10^{14}\,{\rm M}_\odot$ and at all three resolutions. As noted in Section~\ref{sec:Certificate}, a vanishing count is partly by construction, since the algorithm enforces the rule; it shows that the stabilization stages reach the fixed point they are designed to reach, including for haloes crossing the periodic boundary of the simulation box and for hosts whose final polish needs several passes.

The other finders violate the rule in every host. In \textsc{subfind}'s catalogs, 0.27--0.93\% of the particles deviate, mostly host particles that are bound to a satellite within its tidal radius and satellite members beyond $r_J$ (Section~\ref{sec:DensityVsTidal}). The fraction grows with host mass (correlation coefficient 0.8 with $\log M_{200c}$; medians 0.51\%, 0.65\% and 0.80\% for the TNG50, TNG100 and TNG300 hosts), although mass and resolution are not independent in our sample. \textsc{rockstar}'s raw membership deviates far more, 4.9--18.8\% of the particles, because it keeps unbound particles in its haloes by construction. Removing them reduces the deviation to 0.35--2.84\%, which is still larger than \textsc{subfind}'s in every host (by a factor 1.3--3.6, median 1.8): unbinding alone does not produce an equilibrium, because bound particles beyond a satellite's tidal radius, and host particles bound to a satellite, remain where they are.

\subsection{\label{sec:ResFate} Fate of contested material}

The certificate measures departures from a rule that \textsc{c-subfind} enforces, so it cannot by itself show that the rule is physical. The fate test does not refer to any finder's rule: it asks whether the material that only one finder assigns to a satellite remains bound to it over the following snapshots, compared with agreed material of the same binding energy (Section~\ref{sec:Fate}).

\subsubsection{Against \textsc{subfind}}

\begin{figure}
    \centering
    \includegraphics[width=\columnwidth]{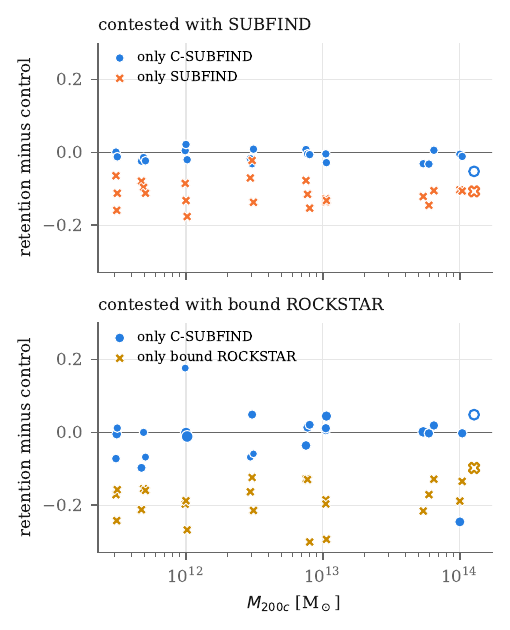}
    \caption{Fate test for the 24 hosts: retention of contested material minus that of its energy-matched control after four snapshots, against host mass. Top: comparison with \textsc{subfind}; bottom: comparison with bound \textsc{rockstar}. Filled circles: material assigned to a satellite only by \textsc{c-subfind}; crosses ($\times$): only by the other finder. In the bottom panel, the area of the circles scales with the logarithm of the number of particles in \textsc{c-subfind}'s exclusive set (ranging from 34 to 9\,517 in the relaxed hosts). Open symbols mark the merging host.}
    \label{fig:fate}
\end{figure}

Material that only \textsc{c-subfind} assigns to a satellite is retained like its energy-matched control: the median difference is $-0.011$ (interquartile range $-0.022$ to $-0.002$) and the largest deficit in any host is $-0.032$. Material that only \textsc{subfind} assigns is lost faster than its control in every host, by 0.112 at the median and by up to 0.176 (Fig.~\ref{fig:fate}). In 22 of the 23 hosts, \textsc{c-subfind}'s exclusive material fares better than \textsc{subfind}'s.

\subsubsection{Against bound \textsc{rockstar}}

The two finders agree on which satellites exist (98.7\% of satellites matched) and differ in 1.6\% of the particles, but they disagree in opposite directions from the comparison with \textsc{subfind}: bound \textsc{rockstar}'s satellites contain 18\% more particles than \textsc{c-subfind}'s, taken mainly from what \textsc{c-subfind} assigns to the host or the fuzz. This material, bound to the satellite in the satellite's frame but not confined by a tidal radius, is lost faster than its energy-matched control in every host, by 0.185 at the median (0.124 to 0.301), and by 0.197 when the 262\,370 particles of all hosts are pooled. The material that only \textsc{c-subfind} assigns is much smaller, 24\,002 particles in all, and behaves like its control ($-0.011$ pooled). Per host, its sets are often small (34--9\,517 particles), which explains the wide host-to-host range; the largest deficit, $-0.246$ in TNG300-1-Dark halo 316 (867 particles), is the one host in which \textsc{c-subfind}'s exclusive material is lost faster than \textsc{rockstar}'s.

The two comparisons therefore bracket the tidal boundary. A density-based finder excludes material within the tidal radius that dynamics confirm is satellite material; a phase-space finder whose structures are only unbound keeps material beyond it that dynamics remove. The boundary given by binding and the tidal radius is the one at which the disputed material, on both sides, behaves like securely bound material of the same energy.

\subsection{\label{sec:ResSelection} Uniqueness of the equilibrium}

When the stabilization stages start from \textsc{subfind}'s partition instead of \textsc{c-subfind}'s own growth, they converge to \textsc{c-subfind}'s catalog to within 0.013--0.10\% of the particles (median 0.038\%), although the two starting partitions differ in 0.31--1.25\% of the particles (median 0.78\%). The stabilization stages thus remove 91--98\% of the initial difference (median 95\%). For a given set of structures, the membership is therefore essentially a property of the particles and the membership rule with $\lambda_{\rm rel}=1$, not of the path taken by the algorithm; with $\lambda_{\rm rel}>1$ it is not (Appendix~\ref{app:ReleaseFactor}). Which structures exist is determined by the seeds, and the finders largely agree on this (Section~\ref{sec:ResAbundance}).


\subsection{\label{sec:ResAbundance} Abundance and satellite masses}

\textsc{c-subfind} finds $0.87-1.04$ times as many satellites with at least 50 particles as \textsc{subfind} (median $0.97$), and the total number of particles in satellites differs from \textsc{subfind}'s by $-0.7\%$ at the median ($-6.2$ to $+5.3\%$). The near-equality of the totals is the sum of two opposite changes: \textsc{c-subfind} adds the isotropic shell inside the tidal radius that \textsc{subfind}'s density contour leaves to the host, and removes material beyond the tidal radius (Section~\ref{sec:DensityVsTidal}). A statement that \textsc{c-subfind}'s satellites are systematically more massive than \textsc{subfind}'s, which a single host can suggest (TNG300-1-Dark halo 1000 gives $+15\%$ at $\lambda_{\rm rel}=1$, Appendix~\ref{app:ReleaseFactor}), does not hold for the sample.

Compared with bound \textsc{rockstar}, \textsc{c-subfind} finds 7.5\% more satellites at the median (0.4--12\%), since about 40\% of \textsc{rockstar}'s raw structures do not keep 20 bound particles (Appendix~\ref{app:Rockstar}), and assigns 18\% fewer particles to them. The bound membership used here reproduces \textsc{rockstar}'s own bound masses: the median ratio of our bound mass to \textsc{rockstar}'s $M_{\rm bound,vir}$ is 1.005 per host (1.000--1.027), with 92\% of the satellites within 10\%.


\subsection{\label{sec:ResTracks} Mass histories}

Tidal stripping can only reduce a satellite's bound mass between pericentres, so an upward jump in a satellite's mass history is a finder artifact unless the satellite accretes. \textsc{c-subfind}'s satellite tracks have a median summed upward jump $U=0$ in 18 of the 23 hosts and at most 0.006 in the others; \textsc{subfind}'s have $U=0.039-0.072$ (median $0.059$), with mass that rises and falls by several per cent between snapshots. \textsc{c-subfind}'s catalogs are made in history mode (Section~\ref{sec:History}), which carries the subhaloes of the previous snapshot forward as seeds, whereas \textsc{subfind} works on each snapshot separately. Part of the smoothness may therefore come from tracking rather than from the membership rule; separating the two requires \textsc{c-subfind} catalogs made without history mode, which we have not analyzed for the sample.


\subsection{\label{sec:Merger} A merging host: TNG300-1-Dark halo 90}

Halo 90 is the one unrelaxed host of the sample: its substructure fraction is 0.47, and its center offset is 0.54 (Table~\ref{tab:sample}), and its \textsc{fof} group links the main halo to three massive neighbors, 3.0--3.5\,Mpc from its center, as \textsc{fof} groups with $b=0.2$ do for a substantial fraction of haloes \cite{More_2011}. The largest of them has $4.8\times10^{13}\,{\rm M}_\odot$ in \textsc{subfind}'s catalog, a third of the central's mass. Both \textsc{subfind} and \textsc{c-subfind}, which work within the group, treat these neighbors as satellites of the central, and they hold about half of the group's satellite mass (40--45\% of the group's particles are in satellites, against about 6\% in the relaxed hosts). All finders disagree more here (Table~\ref{tab:results}): \textsc{subfind}'s certificate is 4.66\%, five times its largest value in the relaxed hosts, \textsc{rockstar}'s 22.9\% (raw) and 6.75\% (bound), and \textsc{c-subfind}'s $1.7\times10^{-6}$ (7 particles).

Two properties of \textsc{c-subfind} show their limits in this host. First, the final polish needs 12 (history mode) and 16 passes to converge, and the final reclaim does not converge: 40--60 particles cycle between a satellite and the host across the three allowed rounds, and 7 of them remain as certificate violations. Better-response dynamics in a hedonic game need not converge (Appendix~\ref{app:GameTheory}); here the cycle involves $10^{-5}$ of the group. Second, every satellite's tidal radius is computed in the field of the main host, whereas satellites near the second system feel its tide more. This is the likely origin of the larger satellite masses relative to \textsc{subfind} ($+10.8\%$, outside the relaxed range) and of the larger selection residual (0.45\%). The fate test nevertheless favors \textsc{c-subfind} in this host as well: against \textsc{subfind}, \textsc{c-subfind}'s exclusive material loses 0.052 relative to its control and \textsc{subfind}'s 0.107; against bound \textsc{rockstar}, \textsc{c-subfind}'s exclusive material is retained better than its control ($+0.049$) and \textsc{rockstar}'s worse ($-0.098$). A tidal limit that accounts for neighboring structures, rather than the designated host alone, would remove the second limitation.


\subsection{\label{sec:Symphony} Comparison with a particle-tracking finder}

We run \textsc{c-subfind} on the Symphony cluster (Section~\ref{sec:Finders}) in two ways: on the \textsc{fof} group of the full snapshot at $z=0$, without history, and in history mode on every third snapshot from 169 to 199 ($z=0.48$ to 0), which span 4.9\,Gyr. Only $z=0.5$ and $z=0$ among these have full particle data, so the inputs of the history run are the tracked particles within $1.6\,R_{\rm vir}$ of the host. Where both exist, they agree: at $z=0.5$ and at $z=0$ the tracked particles include all particles of the \textsc{fof} group within $0.3\,R_{\rm vir}$ and 99.6--100\% within $R_{\rm vir}$, at positions identical to the snapshot to 0.03\,kpc. Subhaloes are matched by position at $z=0$. We compare subhaloes with at least 100 particles within $R_{\rm vir}$ (1.9\,Mpc), for a total of 179 in \textsc{symfind}'s catalog.

\begin{figure*}
    \centering
    \includegraphics[width=\textwidth]{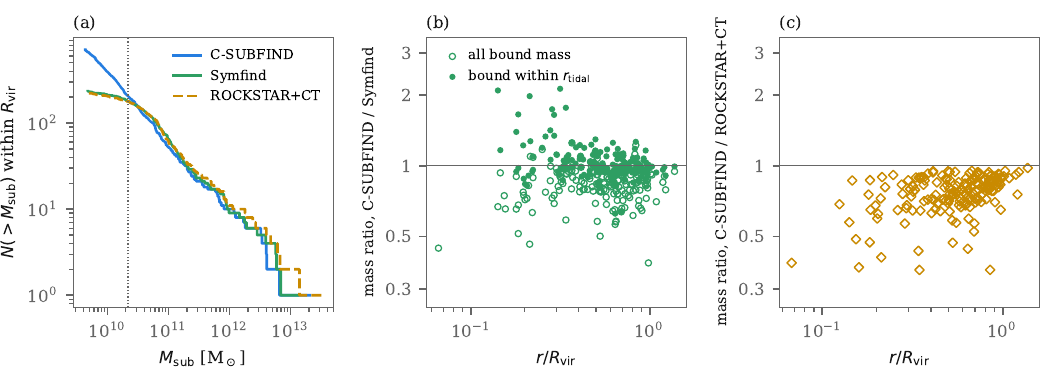}
    \caption{\textsc{c-subfind}, \textsc{symfind} and \textsc{rockstar} with \textsc{consistent-trees} on the Symphony cluster LCluster Halo\_042 at $z=0$ (\textsc{c-subfind} on the full snapshot, without history). (a) Cumulative number of satellites within $R_{\rm vir}$ against mass; the dotted line marks 100 particles. Below about $2\times10^{10}\,{\rm M}_\odot$, the Symphony catalogs are incomplete, as they contain only haloes that once had 300 particles. (b) Ratio of \textsc{c-subfind}'s mass to \textsc{symfind}'s for matched subhaloes with at least 100 particles, against distance from the host: filled, \textsc{symfind}'s bound mass within its tidal radius; open, the bound mass of all its tracked particles. (c) Ratio of \textsc{c-subfind}'s mass to that of \textsc{rockstar} with \textsc{consistent-trees}.}
    \label{fig:symphony}
\end{figure*}

\subsubsection{Recovery}

From the $z=0$ snapshot alone, \textsc{c-subfind} finds 171 of the 179 subhaloes. Seven of the eight others, at 0.76--$0.97\,R_{\rm vir}$, have no particles of the \textsc{fof} group within their half-mass radius: the group does not reach them, and neither does \textsc{c-subfind}. The eighth is a remnant of 126 particles at $0.33\,R_{\rm vir}$. In history mode, whose input includes all tracked particles within $1.6\,R_{\rm vir}$, \textsc{c-subfind} finds all 179. Eleven of them, all within $0.4\,R_{\rm vir}$, have been lost by \textsc{rockstar} with \textsc{consistent-trees} at $z=0$ while \textsc{symfind} still follows them. \textsc{c-subfind} finds ten of these from the single snapshot, at a median of 0.97 of \textsc{symfind}'s mass, and all eleven in history mode.

\subsubsection{Masses}

\textsc{symfind} reports two masses: the bound mass of all its tracked particles, and the bound mass within its tidal radius, the definition closest to \textsc{c-subfind}'s rule. Between 0.3 and $1\,R_{\rm vir}$, \textsc{c-subfind}'s masses are 0.986 times the latter at the median (interquartile range 0.94--1.06, 145 subhaloes) and 0.86 times the former (Fig.~\ref{fig:symphony}b). Within $0.3\,R_{\rm vir}$, \textsc{c-subfind} keeps more than \textsc{symfind}'s tidally limited mass (1.25 at the median, 26 subhaloes): the two tidal cuts differ most where the tide is strongest. \textsc{rockstar}'s masses, which have no tidal limit, are higher by 25\% between 0.3 and $1\,R_{\rm vir}$ and by 47\% within $0.3\,R_{\rm vir}$ (ratios 0.80 and 0.68; Fig.~\ref{fig:symphony}c), as bound \textsc{rockstar}'s are in the TNG hosts (Section~\ref{sec:ResAbundance}).

\subsubsection{Mass histories}

In the snapshots where all three finders follow a subhalo (170 subhaloes), \textsc{c-subfind}'s tracks have a median summed upward jump $U=0.009$, with half below $0.01$. \textsc{symfind}'s tidally limited masses have $U=0.11$; its total bound mass never rises between snapshots. \textsc{rockstar} with \textsc{consistent-trees} has $U<0.01$ in 79\% of the tracks (median $0$); its masses, without a tidal limit, decrease almost monotonically, and \textsc{consistent-trees} interpolates over snapshots at which a subhalo is lost. \textsc{c-subfind}'s upward steps follow the orbit: outside the merger (snapshots 190--196), 89\% of its mass increases above 2\% occur while the subhalo moves outwards, where its tidal radius grows, against 58\% for \textsc{symfind}'s tidally limited masses and 39\% for \textsc{rockstar}'s. They are a property of a tidally limited mass, not of noise. No \textsc{c-subfind} track is broken; tracks that begin after \textsc{symfind}'s (82) belong, in 80 cases, to subhaloes that enter the input region from beyond $1.6\,R_{\rm vir}$. These snapshots are 3 apart, and span 4.9\,Gyr, so $U$ here is not directly comparable to the TNG values, which are measured over five consecutive snapshots (0.68\,Gyr).

\subsubsection{A near-equal merger}

Between snapshots 187 and 196 (2.1 to 0.5\,Gyr ago), the second cluster enters the host's region; at snapshot 190, the two have masses of $1.10$ and $1.08\times10^{14}\,{\rm M}_\odot$. If the central is taken to be the largest structure, it passes to the infalling cluster at snapshots 190--196, and the host is truncated as its satellite, to $7.5\times10^{13}\,{\rm M}_\odot$ at snapshot 193; the median $U$ is then 0.054. With the central subhalo following through its core (Section~\ref{sec:History}), the host remains central and grows steadily, yielding the results above. The infalling cluster is then a satellite, and its tidal radius, computed as for a satellite much lighter than its host, removes about a quarter of its mass ($8.2\times10^{13}$ instead of $1.1\times10^{14}\,{\rm M}_\odot$ at snapshot 190) while the two are of comparable mass.

These results come from one disturbed cluster. They show that, from a single snapshot and the previous catalog, \textsc{c-subfind} recovers the subhaloes that a finder tracking particles from infall recovers and assigns them tidally limited masses consistent with those assignments.


\subsection{\label{sec:Population} Population statistics}

Figure~\ref{fig:population} compares the satellite populations of the three finders in the 23 relaxed hosts at snapshot 99. All quantities are measured from the particles in the same way for every finder: a satellite's center is found with a shrinking sphere on its members, $V_{\rm max}$ is the maximum of $\sqrt{GM(<r)/r}$ over its members at $r\geq2.8\,\epsilon$, and satellites are structures other than the central with at least 20 particles (at least 100 for the radial distribution and the $V_{\rm max}$--$M$ relation).

\subsubsection{Mass function}

The cumulative mass functions in $\mu=M_{\rm sat}/M_{200c}$ have the same shape for all three finders (Fig.~\ref{fig:population}a). Power-law fits $N(>\mu)\propto\mu^{-\alpha}$ for each host over $3\times10^{-4}\le\mu\le10^{-2}$, from 100 particles in every host to the mass above which a host has only a few satellites, give median slopes $\alpha=1.07$ (interquartile range $0.95-1.25$) for \textsc{c-subfind}, $1.09$ ($0.97-1.24$) for \textsc{subfind} and 0.96 (0.90--1.20) for bound \textsc{rockstar}; a fit to the mean mass function of all hosts gives 1.13, 1.13 and 1.04. The differences between finders are much smaller than the scatter between hosts, and the per-host median slopes change by at most 0.03 when the fit extends to $\mu=3\times10^{-2}$. The numbers of satellites with at least 20 particles per host are 318, 328 and 370 at the median.

\subsubsection{Radial distribution}

The satellites of the three finders are distributed alike within their hosts (Fig.~\ref{fig:population}b): 56\% of the satellites with at least 100 particles lie within $R_{200c}$ for each finder, and 4.9\%, 5.0\% and 4.6\% within $0.3\,R_{200c}$. The excess of \textsc{c-subfind} satellites in the hosts' inner regions reported in the submitted version of this work, obtained with $\lambda_{\rm rel}=1.5$ and without the reclaim stage, is not present in the final catalogs.

\subsubsection{Internal structure}

The $V_{\rm max}$--$M_{\rm sat}$ relations coincide (Fig.~\ref{fig:population}c), with slopes $\beta=0.303$, $0.302$ and $0.298$ for \textsc{c-subfind}, \textsc{subfind} and bound \textsc{rockstar}. The bound cores of the satellites, which set $V_{\rm max}$, are therefore the same in all three catalogs.

\subsubsection{Diffuse component}

\begin{figure*}
    \centering
    \includegraphics[width=0.85\textwidth]{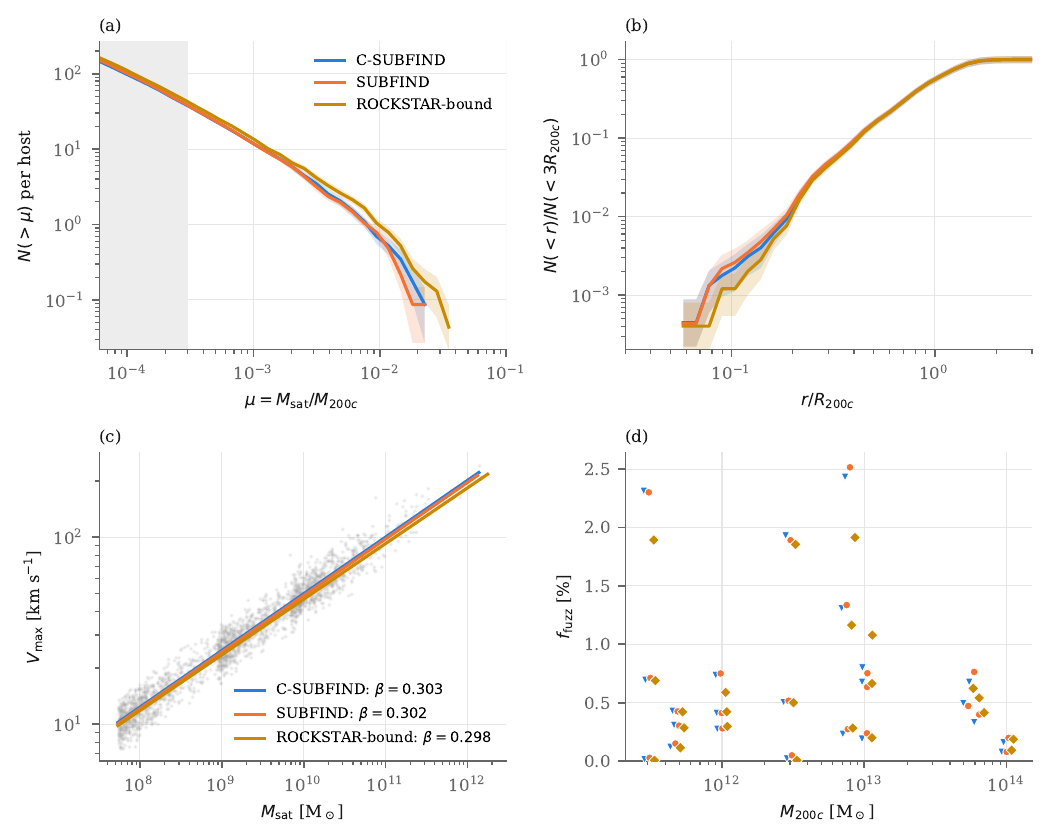}
    \caption{Satellite populations of \textsc{c-subfind}, \textsc{subfind} and bound \textsc{rockstar} in the 23 relaxed hosts at snapshot 99. (a) Cumulative mass function in $\mu=M_{\rm sat}/M_{200c}$, mean over hosts with its standard error (shaded); in the grey band, satellites have fewer than 100 particles in at least one host. (b) Cumulative radial distribution of satellites with at least 100 particles, normalized to those within $3R_{200c}$. (c) $V_{\rm max}$ against mass for satellites with at least 100 particles: power-law fits for each finder, and \textsc{c-subfind}'s satellites as grey points (those of the other finders lie on the same relation). (d) Percentage of the group's particles in no structure, against host mass; the three finders' values for each host are offset slightly in host mass.}
    \label{fig:population}
\end{figure*}

The fraction of the group's particles that belong to no structure is 0.43\% at the median for both \textsc{c-subfind} and \textsc{subfind} (Fig.~\ref{fig:population}d), and differs between them by $-0.01$ percentage points per host at the median ($-0.09$ to $+0.05$). The fractions in satellites are 6.41\% and 6.37\%; bound \textsc{rockstar} assigns 8.0\%, consistent with its larger satellites (Section~\ref{sec:ResAbundance}).

At the population level, the three finders therefore agree: they find the same satellites, with the same bound cores, in the same places. Their differences are at the level of individual particles at satellite boundaries, where the certificate and the fate test of Sections~\ref{sec:ResCertificate} and \ref{sec:ResFate} decide between them, and they largely cancel in the totals.

\subsection{\label{sec:Resolution} Resolution}

To test convergence, we run both finders on the counterparts of the six TNG300-1-Dark hosts (766, 773, 760, 316, 350 and the merging halo 90) in TNG300-2-Dark and TNG300-3-Dark, which have 8 and 64 times fewer particles (Table~\ref{tab:sims}). Each counterpart is the \textsc{fof} group closest to the TNG300-1-Dark host, within $0.063\,R_{200c}$ in all cases, with $M_{200c}$ within 2\% of it. The relaxed hosts have $1.2$--$2.4\times10^5$ particles in TNG300-2-Dark and $1.6$--$3.0\times10^4$ in TNG300-3-Dark. The pipeline, parameters, and snapshots (95--99) are the same as in the main sample.

\begin{table}
\caption{\label{tab:resolution} The six TNG300 hosts at three resolutions: median over the five relaxed hosts, and the merging halo 90. Quantities as in Table~\ref{tab:results}. Satellite counts are summed over the relaxed hosts above a common mass, 50 particles of TNG300-3-Dark ($2.2\times10^{11}\,{\rm M}_\odot$).}
\begin{ruledtabular}
\footnotesize
\begin{tabular}{lccc}
 & TNG300-1 & TNG300-2 & TNG300-3 \\
\hline
\multicolumn{4}{l}{Relaxed hosts (median)} \\
Certificate, \textsc{c-subfind} & 0 & 0 & 0 \\
Certificate, \textsc{subfind} & 0.80\% & 0.55\% & 0.34\% \\
Fate, \textsc{c-subfind} only & $-0.011$ & $-0.008$ & $0.000$ \\
Fate, \textsc{subfind} only & $-0.107$ & $-0.105$ & $-0.133$ \\
$U$, \textsc{c-subfind} & 0 & 0 & 0 \\
$U$, \textsc{subfind} & 0.058 & 0.048 & 0.026 \\
Satellites, \textsc{c-subfind} & 19 & 18 & 16 \\
Satellites, \textsc{subfind} & 19 & 17 & 16 \\
\hline
\multicolumn{4}{l}{Merging host, halo 90} \\
Certificate, \textsc{c-subfind} & $1.7\times10^{-6}$ & 0 & 0 \\
Certificate, \textsc{subfind} & 4.7\% & 4.7\% & 3.2\% \\
Fate, \textsc{c-subfind} only & $-0.051$ & $-0.085$ & $-0.016$ \\
Fate, \textsc{subfind} only & $-0.107$ & $-0.044$ & $+0.001$ \\
$U$, \textsc{c-subfind} & 0.000 & 0.008 & 0.003 \\
$U$, \textsc{subfind} & 0.070 & 0.066 & 0.064 \\
\end{tabular}
\end{ruledtabular}
\end{table}

\textsc{c-subfind}'s catalogs satisfy the equilibrium conditions exactly in every relaxed host at all three resolutions, down to $1.6\times10^4$ particles per host (Table~\ref{tab:resolution}). \textsc{subfind}'s violating fraction falls at lower resolution, from 0.80\% to 0.55\% and 0.34\%, because fewer satellites are resolved and less material lies near their boundaries. At a fixed host, the violating fraction therefore depends on both resolution and host mass (Section~\ref{sec:Certificate}).

The fate test gives the same answer at every resolution in the relaxed hosts: material assigned only by \textsc{subfind} stays bound 10--13\% less often than its agreed control, while material assigned only by \textsc{c-subfind} behaves like its control. In single hosts at the lowest resolution, the disagreement sets hold few particles, and individual values scatter (up to $+0.25$ for \textsc{c-subfind}-only material in one host); the medians are stable. \textsc{c-subfind}'s mass histories have no upward jumps at any resolution (median $U=0$, at most 0.014 in a single host), whereas \textsc{subfind}'s keep a positive median that decreases with resolution.

Above a common mass of $2.2\times10^{11}\,{\rm M}_\odot$, 50 particles of TNG300-3-Dark, the two finders find the same number of satellites within counting noise at all three resolutions. At 20 particles of TNG300-3-Dark ($8.9\times10^{10}\,{\rm M}_\odot$), that run has about a third fewer satellites than the other two with both finders alike (40 and 45 against 58--61), so the loss reflects the resolution of the simulation, not the finder.

In the merging host, \textsc{c-subfind}'s certificate also holds at every resolution, and \textsc{subfind}'s violating fraction stays at 3--5\%. The fate test, however, separates the finders less clearly as the resolution decreases: the deficit of \textsc{subfind}-only material shrinks from $-0.107$ to $-0.044$ and $+0.001$. In this host, the disagreement is concentrated in the two merging cores, which TNG300-3-Dark resolves with few particles; the main sample's fate results for merging systems should therefore be read at TNG300-1-Dark resolution.


\section{\label{sec:Summary} Summary and Conclusion}

Subhalo finders agree on which satellites exist but disagree on which particles belong to them, because each finder decides membership implicitly through the steps of its algorithm. We have made this decision explicit. A particle is admitted by a structure if it is bound to the structure's own members, with the Hubble flow included, and lies within its tidal radius; it belongs to the innermost structure that admits it. Formulated as a coalition-formation game among particles, a catalog that obeys this rule is an equilibrium, and any catalog can be checked against it particle by particle. \textsc{c-subfind} reaches this equilibrium by seeding structures at density peaks, growing them by binding, and then unbinding, tidal stripping, reaccretion, and reclaim.

Applied to 24 hosts from TNG50-1-Dark, TNG100-1-Dark and TNG300-1-Dark, from $3\times10^{11}$ to $10^{14}\,{\rm M}_\odot$, our results show the following.

\begin{enumerate}
    \item \emph{Disagreement between finders is systematic, not noise:} \textsc{c-subfind}'s catalogs satisfy the membership rule exactly in all 23 relaxed hosts. \textsc{subfind}'s violate it for 0.27--0.93\% of the particles, a fraction that grows with host mass, mostly host particles that are bound to a satellite within its tidal radius and satellite members beyond it. \textsc{rockstar}'s raw membership violates it for 4.9--18.8\%, because it keeps unbound particles by construction, and still for 0.35--2.84\% after unbinding, because unbinding removes neither the bound particles beyond a satellite's tidal radius nor the host particles bound to a satellite. This means that each finder carries an implicit membership rule of its own: \textsc{subfind}'s boundary is a density contour, which does not follow the tidal radius, and \textsc{rockstar}'s is a phase-space grouping without a tidal limit, which extends beyond it. The certificate makes these rules visible and measures, for any catalog, how far and where it departs from a physical one.
    \item \emph{For a given set of structures, the boundaries follow from the rule, not from the algorithm:} Starting from \textsc{subfind}'s partition, the stabilization stages reach \textsc{c-subfind}'s own catalog to within 0.013--0.10\% of the particles (median 0.038\%), although the two starting partitions differ in 0.31--1.25\%. This means that, with $\lambda_{\rm rel}=1$, a satellite's membership is a property of the particles and the rule, not of the order of the steps, the starting partition, or other details of the implementation: any code that enforces the same rule should draw the same boundaries.
    \item \emph{The dynamics confirm the tidal boundary on both sides:} Material that only \textsc{c-subfind} assigns to a satellite stays bound over the following snapshots like agreed material of the same binding energy. Material that only \textsc{subfind} assigns, and material that bound \textsc{rockstar} keeps beyond the tidal radius, are lost faster in every host (by 0.112 and 0.185 in retained fraction at the median). This means that the tidal radius is the boundary that the motion of the particles confirms: \textsc{subfind} leaves bound satellite material in the host, and \textsc{rockstar} counts as satellite members particles that are already being stripped.
    \item \emph{Population statistics are robust; the masses of individual satellites are not:} \textsc{c-subfind} and \textsc{subfind} find nearly the same satellites (0.97 times as many with at least 50 particles), with nearly the same total mass ($-0.7\%$ at the median), and their mass functions, radial distributions, $V_{\rm max}$--$M$ relations and diffuse fractions agree. The near-equality of the totals is the sum of two opposite changes: \textsc{c-subfind} adds the shell inside the tidal radius that \textsc{subfind}'s density contour leaves to the host, and removes material beyond the tidal radius. Bound \textsc{rockstar}'s satellites, in contrast, contain 18\% more particles than \textsc{c-subfind}'s, taken mainly from material bound in the satellite's frame but not confined by a tidal radius, which the fate test shows is being stripped. This means that agreement in population statistics does not show that two finders draw the same boundaries, and that satellite masses can differ systematically between finders, by 18\% in the case of \textsc{rockstar}, according to how they treat material near the tidal radius.
    \item \emph{Mass histories are consistent with tidal stripping:} In history mode, \textsc{c-subfind}'s satellite masses do not rise between snapshots in 18 of the 23 hosts ($U\leq0.006$ in the others), as tidal stripping requires, whereas \textsc{subfind}'s rise and fall by several per cent ($U=0.059$). On a Symphony cluster, \textsc{c-subfind} recovers all 179 subhaloes that the particle-tracking finder \textsc{symfind} follows within $R_{\rm vir}$, and beyond $0.3\,R_{\rm vir}$ its masses agree with \textsc{symfind}'s tidally limited masses to 1--2\% at the median. This means that \textsc{c-subfind}'s mass histories can be used to follow the stripping of individual satellites, whereas \textsc{subfind}'s upward jumps are finder artifacts; part of this smoothness may come from history mode rather than from the membership rule, which a comparison without history mode will separate. It also means that two independent methods that impose a tidal limit arrive at the same satellites with the same masses.
\end{enumerate}

Three conclusions follow. First, the boundary of a satellite need not be an implicit by-product of a finder's algorithm: stated as an equilibrium condition, it can be enforced, checked in any catalog, and tested against the particles' subsequent motion. Second, the tidal radius is the boundary that the dynamics confirm; density contours and unbinding alone place it on either side. Third, the certificate is useful beyond \textsc{c-subfind}: it measures, for any catalog, how far its membership departs from a physical rule, and where. Studies that rely on the masses, stripping or survival of individual satellites, such as subhalo abundance matching, satellite orbits or the tidal disruption of substructure, may therefore be sensitive to this choice, even where population statistics are not.

These results hold for relaxed hosts from $3\times10^{11}$ to $10^{14}\,{\rm M}_\odot$; more massive clusters and disturbed hosts are represented only by the single merging host and the Symphony cluster, and remain to be tested on larger samples. The merging host TNG300-1-Dark halo 90 shows where the present method reaches its limit: reclaim does not fully settle (7 violations remain), and every tidal radius is computed in the field of one designated host, although satellites near the second system feel its tide more strongly. Both limitations share a single cause and point to a single extension: a tidal limit that accounts for neighboring structures. These results motivate applying the method to the full hydrodynamical simulations, in which gas and stars enter the potential while the membership rule is unchanged: there, the masses and survival of individual satellites determine which galaxies they host, and the choice of boundary may matter most.


\appendix

\section{\label{app:GameTheory} The equilibrium conditions}

\subsubsection{Conventions}

In the game of Section~\ref{sec:Game}, the admission of particle $i$ by a structure $S$ is evaluated against the current members of $S$, excluding $i$ itself; the contribution of a single particle to a structure's potential, center, and bulk velocity is negligible for the structures considered ($\geq N_{\rm min}=20$ particles), and excluding it makes admission a property of the structure, not of the particle's own presence. The rank $\rho_i(S)$ orders the structures as in Eq.~(\ref{eq:preference}), with $\rho_i(f)=0$ for the fuzz, which admits every particle. A particle that joins a structure is tested with radius $r_J$ ($\lambda=1$); a particle that remains is tested with $\lambda_{\rm rel}r_J$.

\subsubsection{Proposition}

A partition $\mathbf{s}^*$ is a Nash equilibrium, Eq.~(\ref{eq:nash}), if and only if it satisfies (E1) and (E2).

\subsubsection{Proof}

Suppose (E1) fails for particle $i$: its own structure does not admit it, so $u_i(\mathbf{s}^*)=-\infty$. Moving to the fuzz gives $u_i=\rho_i(f)=0>-\infty$, a profitable deviation, so $\mathbf{s}^*$ is not an equilibrium. Suppose (E1) holds but (E2) fails for $i$: some structure $S$ with $\rho_i(S)>\rho_i(s_i^*)$ admits $i$. Then $u_i(\mathbf{s}^*)=\rho_i(s_i^*)<\rho_i(S)=u_i(S,\mathbf{s}^*_{-i})$, again a profitable deviation. Conversely, suppose (E1) and (E2) hold. Then $u_i(\mathbf{s}^*)=\rho_i(s_i^*)$ for every $i$. A deviation to a structure that does not admit $i$ yields $-\infty$; a deviation to a structure that admits $i$ but is ranked lower yields a smaller payoff; and by (E2) no structure ranked higher admits $i$. Hence no particle has a profitable deviation, and $\mathbf{s}^*$ is a Nash equilibrium. $\square$

\subsubsection{Relation to coalition-formation games}

The game is a coalition-formation (hedonic) game \cite{Banerjee_2001, Bogomolnaia_Jackson_2002}: each particle's payoff depends only on the structure to which it belongs. The admission rule plays the role of the coalition's consent, so the equilibrium defined here corresponds to individual stability in the terminology of Ref.~\cite{Bogomolnaia_Jackson_2002}: no player can move to a coalition it prefers that would accept it. Unlike in the general case, consent is not a preference of the members but a physical condition (binding and the tidal radius), which depends on the coalition's full membership through $E_i$ and $r_J$. Payoffs are ordinal and not transferable, so the game is not cooperative in the transferable-utility sense.

\subsubsection{Existence and convergence}

The existence of individually stable partitions is not guaranteed in general hedonic games, and better-response dynamics need not converge. Here, the reclaim stage (Section~\ref{sec:Final Host Reaccretion and Unbinding}) implements better-response dynamics: in each move, a particle either joins a higher-ranked structure that admits it or leaves a structure that no longer admits it. In 15 of the 23 relaxed hosts, these dynamics reached a fixed point without intervention. In the other 8, a few particles cycled between two structures and were frozen after their fourth change: 1--52 particles per host over the five snapshots (29 and 52 in TNG100-1-Dark haloes 246 and 774, at most 2 in the others), out of about $10^6$. The certificate of Section~\ref{sec:Certificate} found no violation in the final catalog of any relaxed host, so the frozen particles end in structures that admit them. In the merging host TNG300-1-Dark halo 90, the dynamics did not settle: up to 15\,191 particles were frozen in a single reclaim, and 40--60 particles cycled between a satellite and the host through the final reclaim--polish rounds, of which 7 remain as violations ($1.7\times10^{-6}$ of the group; Section~\ref{sec:Merger}). Equilibrium is therefore a property that the certificate verifies for each catalog, not one that the algorithm guarantees.

\subsubsection{The band of equilibria for $\lambda_{\rm rel}>1$}

With hysteresis, a particle bound to a satellite and located in the shell $r_J<r<\lambda_{\rm rel}r_J$ satisfies (E1) if it is a member (it may stay) and does not violate (E2) if it is not (it may not join). Both assignments are therefore stable, and the game has a set of equilibria that differ in the membership of this shell. With $\lambda_{\rm rel}=1$, joining and staying are governed by the same radius; this degeneracy disappears, and different starting partitions converge to the same catalog to within $\lesssim0.1\%$ of particles (Section~\ref{sec:Results}). The choice $\lambda_{\rm rel}=1$ is discussed in Appendix~\ref{app:ReleaseFactor}.


\section{\label{app:ReleaseFactor} Choice of the release factor}

The release factor $\lambda_{\rm rel}$ (Section~\ref{sec:Game}) is the only free parameter of the membership rule: satellites claim particles within $r_J$ and keep members out to $\lambda_{\rm rel}r_J$. A value above unity was originally motivated by the non-spherical tidal surface and by bound orbits that make excursions beyond $r_J$. We tested $\lambda_{\rm rel}=1.0$, $1.25$, $1.5$ and $2.0$ on the two pilot hosts, TNG300-1-Dark haloes 1000 and 401.

\subsubsection{Dependence of the catalog on $\lambda_{\rm rel}$}

For halo 1000, the number of satellites and the fraction of particles in satellites change only mildly over $1.25\leq\lambda_{\rm rel}\leq2$ (400, 406 and 410 satellites; 18.4\%, 19.0\% and 19.1\% of the particles), and more strongly from $\lambda_{\rm rel}=1$ (389 satellites; 17.1\%). The satellite mass relative to \textsc{subfind} grows from $+15\%$ at $\lambda_{\rm rel}=1$ to $+27\%$ at 1.5 in halo 1000, and from $+3\%$ to $+14\%$ in halo 401 (Table~\ref{tab:lambda}): a substantial part of the mass difference between the finders is determined by the treatment of the shell $r_J<r<\lambda_{\rm rel}r_J$.

\subsubsection{The dynamical test}

The fate test of Section~\ref{sec:Fate}, with \textsc{c-subfind}'s extra material split at $s_0$ into the part inside the remnant's $r_J$ and the part in the shell beyond it, decides which treatment is physical (Table~\ref{tab:lambda}). At $\lambda_{\rm rel}=1.5$, the material inside $r_J$ is retained like agreed satellite material of the same binding energy in both hosts, whereas the shell material loses its binding faster than its energy-matched control: by a factor of 2.4 in halo 1000 (13\% against 5.4\% lost over four snapshots) and much more strongly in the stronger tidal field of halo 401 (62\% against 43\%). Material that \textsc{subfind} assigns beyond $r_J$ behaves in the same way. The shell is therefore material being stripped, not orbital material that returns.

\subsubsection{Uniqueness}

At $\lambda_{\rm rel}=1$, the equilibrium-selection test converges from \textsc{subfind}'s partition to within 0.068\% (halo 1000) and 0.056\% (halo 401) of \textsc{c-subfind}'s catalog; at $\lambda_{\rm rel}=1.5$ the residual differences are 1.38\% and 0.55\%, the shell of the band of equilibria described in Appendix~\ref{app:GameTheory}.

On both grounds, we adopt $\lambda_{\rm rel}=1$ throughout: the tidal radius is the boundary that subsequent dynamics confirm, and, with it, the equilibrium is essentially unique. With $\lambda_{\rm rel}=1$, \textsc{c-subfind}'s extra material relative to \textsc{subfind} is retained within 1--2 percentage points of its energy-matched control in both hosts (Section~\ref{sec:Results}).

\begin{table}
\caption{\label{tab:lambda} Effect of the release factor on the pilot hosts. Satellite mass relative to \textsc{subfind}; retention after four snapshots of \textsc{c-subfind}-only material inside $r_J$ and in the shell $r_J$--$1.5\,r_J$, each with its energy-matched agreed control (fate test against \textsc{subfind}, $\lambda_{\rm rel}=1.5$); and the residual fraction of particles assigned differently when the stabilization stages start from \textsc{subfind}'s partition.}
\begin{ruledtabular}
\footnotesize
\begin{tabular}{lcc}
 & Halo 1000 & Halo 401 \\
\hline
Satellite mass vs \textsc{subfind}, \\ $\lambda_{\rm rel}=1.0$ / 1.5 & $+15\%$ / $+27\%$ & $+3\%$ / $+14\%$ \\
Inside $r_J$: \\ retained / control & 0.962 / 0.965 & 0.755 / 0.777 \\
Shell $r_J$--$1.5\,r_J$: \\ retained / control & 0.870 / 0.946 & 0.385 / 0.569 \\
Selection residual, \\ $\lambda_{\rm rel}=1.0$ / 1.5 & 0.068\% / 1.38\% & 0.056\% / 0.55\% \\
\end{tabular}
\end{ruledtabular}
\end{table}


\section{\label{app:Rockstar} \textsc{rockstar} set-up}

\subsubsection{Input}

For each host and snapshot, the dark-matter particles of the \textsc{fof} group (the same particles used by \textsc{c-subfind}) are written to a single Gadget-2 binary snapshot. The group is recentered in a cubic box with side length $\approx 2.2$ times its largest extent, and particle identifiers are renumbered consecutively, preserving the mapping to the simulation identifiers, so that 32-bit identifiers suffice. Positions and velocities are written in the simulation's code units.

\subsubsection{Configuration}

\textsc{rockstar} \cite{Behroozi_ROCKSTAR_2013} is run on one snapshot at a time, with the force resolution set to the comoving softening of the simulation, a minimum output size of 20 particles, periodic boundaries disabled (the recentered box is padded), and full particle output enabled. Its temporal mode and \textsc{consistent-trees} are not used here; the comparison with \textsc{rockstar} as normally used, with temporal linking, is made with the published Symphony catalogs (Section~\ref{sec:Finders}).

\subsubsection{Raw membership}

Each \textsc{rockstar} structure other than the host is unbound iteratively with Eq.~(\ref{eq:energy}), using its own members and a tree potential, exactly as in the certificate; when more than 1\% of the members are unbound, the most unbound quarter is removed per pass. Structures left with fewer than 20 bound particles are dissolved. Removed particles are offered to the host, which is brought to its bound fixed point together with them; particles bound to no structure form the fuzz. This bound version is the particle-level analog of the bound masses that \textsc{rockstar} reports, but not identical to them: \textsc{rockstar} evaluates boundness relative to the halo's core velocity, within its virial radius and including its subhaloes' particles, whereas here each structure is unbound with its exclusive members. For satellites with at least 100 bound particles, the bound mass obtained here agrees with \textsc{rockstar}'s own bound virial mass: the median ratio per host is $1.000-1.027$ (median $1.005$), with 72--99\% of the satellites within 10\% (median 92\%).

\subsubsection{Bound membership}

Each \textsc{rockstar} structure other than the host is unbound iteratively with Eq.~(\ref{eq:energy}), using its own members and a tree potential, exactly as in the certificate; when more than 1\% of the members are unbound, the most unbound quarter is removed per pass. Structures left with fewer than 20 bound particles are dissolved. Removed particles are offered to the host, which is brought to its bound fixed point together with them; particles bound to no structure form the fuzz. This bound version is the particle-level analog of the bound masses that \textsc{rockstar} reports, but not identical to them: \textsc{rockstar} evaluates boundness relative to the halo's core velocity, within its virial radius and including its subhaloes' particles, whereas here each structure is unbound with its exclusive members. For satellites with at least 100 bound particles, the bound mass obtained here agrees with \textsc{rockstar}'s own bound virial mass: the median ratio per host is $1.000-1.027$ (median $1.005$), with 72--99\% of the satellites within 10\% (median 92\%).

\subsubsection{Effect of unbinding}

About 40\% of the raw \textsc{rockstar} structures (39\% in halo 1000, 43\% in halo 401) are left with fewer than 20 bound particles and are dissolved; the satellite mass falls from 37\% to 23\% of the host's particles in halo 1000, and from 27\% to 11\% in halo 401.


\section{\label{app:PerHost} Host sample and per-host results}

\begin{table*}
\caption{\label{tab:sample} Host sample: simulation, FoF identifier at $z=0$, $M_{200c}$, $R_{200c}$, number of dark-matter particles in the FoF group, substructure fraction $f_{\rm sub}$ and center offset $x_{\rm off}$ (Section~\ref{sec:Sample}). TNG300-1-Dark haloes 1000 and 401 are the pilot hosts used for the choice of the release factor and the \textsc{rockstar} set-up (Appendices~\ref{app:ReleaseFactor} and \ref{app:Rockstar}) and are not part of the 24-host sample of Section~\ref{sec:Results}; halo 1000 does not pass the relaxation cuts. Halo 90 is the unrelaxed merging host.}
\begin{ruledtabular}
\begin{tabular}{lrcrrcc}
Run & ID & $M_{200c}$ [M$_\odot$] & $R_{200c}$ [kpc] & $N_{\rm DM}$ & $f_{\rm sub}$ & $x_{\rm off}$ \\
\hline
TNG50-1-Dark  & 638  & $3.08\times10^{11}$ & 142.4 & 651\,893   & 0.093 & 0.045 \\
TNG50-1-Dark  & 644  & $3.15\times10^{11}$ & 143.5 & 650\,459   & 0.071 & 0.039 \\
TNG50-1-Dark  & 646  & $3.12\times10^{11}$ & 143.0 & 647\,413   & 0.063 & 0.053 \\
TNG50-1-Dark  & 434  & $4.73\times10^{11}$ & 164.3 & 1\,002\,640 & 0.061 & 0.045 \\
TNG50-1-Dark  & 435  & $4.90\times10^{11}$ & 166.3 & 993\,004   & 0.047 & 0.006 \\
TNG50-1-Dark  & 432  & $5.06\times10^{11}$ & 168.0 & 1\,007\,353 & 0.032 & 0.028 \\
TNG50-1-Dark  & 252  & $9.87\times10^{11}$ & 209.9 & 1\,919\,071 & 0.050 & 0.009 \\
TNG50-1-Dark  & 231  & $1.00\times10^{12}$ & 211.1 & 2\,148\,319 & 0.071 & 0.045 \\
TNG50-1-Dark  & 242  & $1.02\times10^{12}$ & 212.3 & 2\,047\,093 & 0.056 & 0.044 \\
TNG100-1-Dark & 767  & $2.95\times10^{12}$ & 302.3 & 408\,329   & 0.079 & 0.057 \\
TNG100-1-Dark & 774  & $3.04\times10^{12}$ & 305.6 & 401\,037   & 0.072 & 0.066 \\
TNG100-1-Dark & 784  & $3.11\times10^{12}$ & 307.7 & 393\,788   & 0.042 & 0.061 \\
TNG100-1-Dark & 325  & $7.52\times10^{12}$ & 413.2 & 994\,643   & 0.092 & 0.016 \\
TNG100-1-Dark & 323  & $7.72\times10^{12}$ & 416.7 & 1\,002\,614 & 0.081 & 0.051 \\
TNG100-1-Dark & 326  & $8.00\times10^{12}$ & 421.7 & 994\,333   & 0.082 & 0.026 \\
TNG100-1-Dark & 218  & $1.05\times10^{13}$ & 461.8 & 1\,453\,509 & 0.084 & 0.055 \\
TNG100-1-Dark & 230  & $1.05\times10^{13}$ & 462.3 & 1\,358\,258 & 0.085 & 0.050 \\
TNG100-1-Dark & 246  & $1.06\times10^{13}$ & 463.2 & 1\,299\,405 & 0.069 & 0.013 \\
TNG300-1-Dark & 1000 & $3.87\times10^{13}$ & 713.0 & 788\,001   & 0.199 & 0.176 \\
TNG300-1-Dark & 766  & $5.40\times10^{13}$ & 797.3 & 1\,001\,689 & 0.076 & 0.056 \\
TNG300-1-Dark & 773  & $5.94\times10^{13}$ & 822.6 & 992\,497   & 0.072 & 0.068 \\
TNG300-1-Dark & 760  & $6.46\times10^{13}$ & 846.2 & 1\,012\,279 & 0.065 & 0.045 \\
TNG300-1-Dark & 316  & $1.00\times10^{14}$ & 979.8 & 1\,910\,006 & 0.079 & 0.054 \\
TNG300-1-Dark & 401  & $1.01\times10^{14}$ & 982.1 & 1\,624\,632 & 0.081 & 0.055 \\
TNG300-1-Dark & 350  & $1.04\times10^{14}$ & 990.7 & 1\,775\,952 & 0.070 & 0.053 \\
TNG300-1-Dark & 90   & $1.27\times10^{14}$ & 1058.7 & 4\,172\,394 & 0.465 & 0.543 \\
\end{tabular}
\end{ruledtabular}
\end{table*}

\begin{table*}
\caption{\label{tab:perhost} Per-host results at snapshot 99. Certificate: percentage of particles violating the equilibrium conditions at $\delta=10^{-3}$ for \textsc{c-subfind}, \textsc{subfind}, raw and bound \textsc{rockstar}. Fate: retention after four snapshots minus that of the energy-matched control, for material assigned to a satellite only by \textsc{c-subfind} (A) or only by the other finder (B), against \textsc{subfind} and against bound \textsc{rockstar}. $U_{\rm SF}$: median summed upward mass jump of \textsc{subfind}'s tracks (\textsc{c-subfind}: $\leq0.006$ in every host). $N_{50}$: ratio of the numbers of satellites with $\geq50$ particles, \textsc{c-subfind} / \textsc{subfind}. $\Delta M_{\rm SF}$: particles in satellites, \textsc{c-subfind} relative to \textsc{subfind}; $\Delta M_{\rm RS}$: bound \textsc{rockstar} relative to \textsc{c-subfind} (\%).}
\begin{ruledtabular}
\footnotesize
\setlength{\tabcolsep}{3pt}
\begin{tabular}{lrcccccccccccc}
 & & \multicolumn{4}{c}{Certificate (\%)} & \multicolumn{2}{c}{Fate vs \textsc{subfind}} & \multicolumn{2}{c}{Fate vs bound \textsc{rockstar}} & & & & \\
Run & ID & C-SF & SF & RS & RS$_{\rm b}$ & A & B & A & B & $U_{\rm SF}$ & $N_{50}$ & $\Delta M_{\rm SF}$ & $\Delta M_{\rm RS}$ \\
\hline
TNG50 & 638 & 0 & 0.53 & 6.40 & 0.81 & $+0.001$ & $-0.064$ & $-0.072$ & $-0.171$ & 0.059 & 1.01 & $+1.2$ & $+13.4$ \\
TNG50 & 646 & 0 & 0.54 & 5.91 & 1.12 & $-0.013$ & $-0.159$ & $-0.005$ & $-0.242$ & 0.039 & 0.90 & $-2.5$ & $+21.4$ \\
TNG50 & 644 & 0 & 0.44 & 8.42 & 0.69 & $-0.012$ & $-0.112$ & $+0.012$ & $-0.157$ & 0.062 & 1.04 & $+1.6$ & $+10.8$ \\
TNG50 & 434 & 0 & 0.51 & 7.85 & 0.75 & $-0.024$ & $-0.079$ & $-0.097$ & $-0.212$ & 0.052 & 0.95 & $-0.7$ & $+12.8$ \\
TNG50 & 435 & 0 & 0.27 & 9.01 & 0.35 & $-0.014$ & $-0.096$ & $+0.000$ & $-0.155$ & 0.068 & 1.01 & $+0.6$ & $+8.5$ \\
TNG50 & 432 & 0 & 0.28 & 10.14 & 0.35 & $-0.023$ & $-0.112$ & $-0.068$ & $-0.159$ & 0.053 & 0.95 & $-2.0$ & $+15.0$ \\
TNG50 & 252 & 0 & 0.35 & 5.24 & 0.45 & $+0.005$ & $-0.085$ & $+0.177$ & $-0.197$ & 0.061 & 0.97 & $+1.4$ & $+11.9$ \\
TNG50 & 231 & 0 & 0.54 & 9.69 & 1.12 & $+0.022$ & $-0.132$ & $-0.000$ & $-0.188$ & 0.065 & 1.00 & $+1.9$ & $+16.8$ \\
TNG50 & 242 & 0 & 0.53 & 9.22 & 1.76 & $-0.020$ & $-0.176$ & $-0.011$ & $-0.268$ & 0.072 & 1.00 & $+5.3$ & $+27.0$ \\
TNG100 & 767 & 0 & 0.51 & 5.57 & 1.23 & $-0.017$ & $-0.070$ & $-0.068$ & $-0.163$ & 0.062 & 0.97 & $-1.3$ & $+18.2$ \\
TNG100 & 774 & 0 & 0.42 & 6.50 & 0.80 & $-0.031$ & $-0.022$ & $+0.049$ & $-0.124$ & 0.064 & 0.93 & $-2.1$ & $+15.1$ \\
TNG100 & 784 & 0 & 0.46 & 4.88 & 0.96 & $+0.009$ & $-0.137$ & $-0.059$ & $-0.214$ & 0.055 & 0.87 & $-4.6$ & $+27.5$ \\
TNG100 & 325 & 0 & 0.64 & 9.49 & 1.03 & $+0.008$ & $-0.077$ & $-0.036$ & $-0.128$ & 0.058 & 0.97 & $+0.6$ & $+10.9$ \\
TNG100 & 323 & 0 & 0.68 & 18.79 & 1.50 & $-0.004$ & $-0.115$ & $+0.014$ & $-0.130$ & 0.059 & 0.94 & $-1.6$ & $+18.4$ \\
TNG100 & 326 & 0 & 0.65 & 9.27 & 1.19 & $-0.006$ & $-0.153$ & $+0.021$ & $-0.301$ & 0.067 & 0.93 & $-1.6$ & $+27.3$ \\
TNG100 & 218 & 0 & 0.78 & 12.34 & 1.56 & $-0.004$ & $-0.127$ & $+0.007$ & $-0.185$ & 0.057 & 0.97 & $-2.9$ & $+23.8$ \\
TNG100 & 230 & 0 & 0.93 & 8.62 & 1.26 & $-0.004$ & $-0.136$ & $+0.011$ & $-0.197$ & 0.050 & 0.96 & $+3.3$ & $+13.5$ \\
TNG100 & 246 & 0 & 0.79 & 12.70 & 2.84 & $-0.028$ & $-0.132$ & $+0.045$ & $-0.294$ & 0.067 & 1.01 & $+4.5$ & $+56.0$ \\
TNG300 & 766 & 0 & 0.87 & 9.01 & 1.79 & $-0.031$ & $-0.121$ & $+0.001$ & $-0.216$ & 0.044 & 1.00 & $+3.5$ & $+22.3$ \\
TNG300 & 773 & 0 & 0.75 & 9.82 & 1.50 & $-0.032$ & $-0.145$ & $-0.003$ & $-0.171$ & 0.058 & 0.98 & $-2.5$ & $+26.7$ \\
TNG300 & 760 & 0 & 0.80 & 9.39 & 1.46 & $+0.006$ & $-0.105$ & $+0.019$ & $-0.129$ & 0.061 & 0.93 & $-2.8$ & $+30.1$ \\
TNG300 & 316 & 0 & 0.74 & 14.09 & 1.29 & $-0.005$ & $-0.103$ & $-0.246$ & $-0.189$ & 0.058 & 0.97 & $-0.5$ & $+16.2$ \\
TNG300 & 350 & 0 & 0.81 & 11.90 & 1.43 & $-0.011$ & $-0.106$ & $-0.002$ & $-0.134$ & 0.067 & 0.94 & $-6.2$ & $+25.9$ \\
TNG300 & 90 & 1.7e-04 & 4.66 & 22.88 & 6.75 & $-0.052$ & $-0.107$ & $+0.049$ & $-0.098$ & 0.070 & 1.00 & $+10.8$ & $-1.9$ \\
\end{tabular}
\end{ruledtabular}
\end{table*}


\section*{\label{sec:Acknowledgments} Acknowledgments}

The authors thank Dr.~Surhud More for his input on this work. The authors also thank the IllustrisTNG collaboration for making the IllustrisTNG simulation data publicly available and for providing access to the associated computational resources through the IllustrisTNG Jupyter server, which were used in the analysis presented in this work. The authors also thank the developers and maintainers of the \textsc{subfind} algorithm for making the corresponding subhalo catalogs available for the IllustrisTNG simulations, which enabled the comparisons and validation presented in this study.
The authors also thank P.~Behroozi for making the \textsc{rockstar} halo finder \cite{Behroozi_ROCKSTAR_2013} and the \textsc{consistent-trees} merger-tree code \cite{Behroozi_ROCKSTARCT_2013} publicly available; we ran \textsc{rockstar} on the TNG hosts ourselves. This work uses the Symphony suite of cosmological zoom-in simulations \cite{Nadler_SYMPHONY_2023}, its public particle data and its \textsc{rockstar} and \textsc{consistent-trees} catalogs, and the \textsc{symfind} subhalo catalogs \cite{Mansfield_SYMFIND_2024}, accessed with the \textsc{symlib} library. We thank the \textsc{Symphony} and \textsc{symfind} teams for making these data and tools publicly available.

J.S. acknowledges the Dr. T.M.A. Pai Fellowship awarded for the Ph.D. program at Manipal Academy of Higher Education (MAHE), Manipal. The Manipal Centre for Natural Sciences (MCNS), MAHE, is also acknowledged for providing computational facilities and support.

The flowchart in Fig.~\ref{fig:flowchart} illustrates the pipeline and is rendered using TikZ. The authors used Claude (Anthropic) as an assistant for code development and testing, drawing figures, and editing parts of the text. All methods, results, and conclusions were checked by the authors, who take full responsibility for the content.


\section*{\label{sec:Data Availability} Data Availability}

The IllustrisTNG simulations used in this work (TNG50-1-Dark, TNG100-1-Dark and TNG300-1-Dark, and TNG300-2-Dark and TNG300-3-Dark for the resolution test), together with their \textsc{subfind} catalogs, are publicly available at \url{https://www.tng-project.org} \cite{Nelson_TNGPDR_2019}. The Symphony simulations and their \textsc{rockstar} and \textsc{consistent-trees} catalogs \cite{Nadler_SYMPHONY_2023, Behroozi_ROCKSTAR_2013, Behroozi_ROCKSTARCT_2013}, and the \textsc{symfind} catalogs \cite{Mansfield_SYMFIND_2024}, are publicly available through the Symphony data release. The dark-matter version of the \textsc{c-subfind} software developed in this study will be made publicly available upon publication at \url{https://gitlab.com/jayesh.d.saraswat/c-subfind-dm} (version v1.0 was used for all results in this article; version v1.1 is faster and produces the same catalogs), and until then it is available from the authors upon request. The \textsc{c-subfind} and \textsc{rockstar} catalogs produced in this study, and the scripts that reproduce the tests, are available from the authors upon reasonable request.

\bibliographystyle{apsrev4-2}
\bibliography{apssamp}

\end{document}